\documentclass[oneside,reqno]{amsart}

\usepackage{amsaddr}
\usepackage{amsmath}
\usepackage{amssymb}
\usepackage{amsfonts}   
\usepackage{booktabs}    
\usepackage{nicefrac}       
\usepackage{microtype}      
\usepackage{bm}
\usepackage{dsfont}
\usepackage{color,soul}
\usepackage[round]{natbib}
\usepackage{tabularx}
\usepackage{graphicx}
\usepackage{caption}
\usepackage{subcaption}
\usepackage[margin=3cm]{geometry}
\usepackage[onehalfspacing]{setspace}
\usepackage{hyperref}  	    
\usepackage{multirow}

\newtheorem{theorem}{Theorem}[section]
\newtheorem{lemma}[theorem]{Lemma}

\newtheorem{proposition}[theorem]{Proposition}
\theoremstyle{definition}
\newtheorem{definition}[theorem]{Definition}

\theoremstyle{remark}
\newtheorem{remark}{Remark}[section]

\newcommand{\Nd}{\mathcal{N}}

\newcommand{\XX}{\mathcal{X}}

\newcommand{\e}{\mathbf{e}}
\newcommand{\E}{\operatorname{E}}
\newcommand{\Cov}{\operatorname{Cov}}
\newcommand{\Var}{\operatorname{Var}}
\newcommand{\sd}{\operatorname{SD}}

\newcommand*\diff{\mathop{}\!\mathrm{d}}

\DeclareMathOperator{\supp}{supp}

\DeclareMathOperator{\diag}{diag}
\DeclareMathOperator{\atan}{atan2}
\newcommand{\x}{\mathbf{x}}
\newcommand{\y}{\mathbf{y}}
\newcommand{\z}{\mathbf{z}}

\newcommand{\Y}{\mathbf{Y}}

\newcommand{\B}{\boldsymbol{\beta}}
\newcommand{\f}{\mathbf{f}}
\newcommand{\F}{\mathbf{F}}
\newcommand{\D}{\mathbf{D}}
\newcommand{\M}{\mathbf{M}}
\newcommand{\g}{\boldsymbol{g}}
\newcommand{\G}{\mathcal{G}}
\newcommand{\Q}{\mathbf{Q}}
\renewcommand{\E}{\operatorname{E}}

\newcommand{\trace}{\operatorname{trace}}

\newcommand{\Id}{\mathbf{I}}

\numberwithin{equation}{section}

\begin{document}
	
	\title[Optimal Design for Reference Bands]%
		{Optimal Design for Confidence and Reference Bands 
			\\
			in Linear Mixed Models
			\\
			{\small{with application to a calibration experiment in ophthalmology}}}
	
	
	\author{Maryna Prus}
	\address{Maryna Prus. Biostatistics Unit, University of Hohenheim, Stuttgart, Germany}
	\email{maryna.prus@uni-hohenheim.de}
	
	\author{Lenka Filov\'a}
	\address{Lenka Filov\'a. Faculty of Mathematics, Physics and Informatics, Comenius University Bratislava}
	\email{lenka.filova@fmph.uniba.sk}
	
	\author{Rainer Schwabe}
	\thanks{Corresponding author: Rainer Schwabe. 
		\textit{E-mail address}: \texttt{rainer.schwabe@ovgu.de}}
	\address{Rainer Schwabe. Otto von Guericke University Magdeburg,
		Institute for Mathematical Stochastics 
		}
	\email{rainer.schwabe@ovgu.de}

	\date{}
	
	
\begin{abstract}
	Reference bands are a frequently used tool in medical diagnostics.
	When the diagnostic test is based on an experimental situation,
	the reference band may be determined by a calibration study 
	on a representative sample of healthy test persons.
	The performance of the test is then influenced 
	by the settings of the covariates involved.
	In a calibration experiment,
	these settings may be chosen by the experimenter,
	and this choice is called the experimental design.
	We propose a design criterion
	which accounts for the quality of the performance of the diagnostic test
	and derive a characterization of the optimal designs 
	with respect to this criterion.
	The findings are illustrated by an example
	from visual field examination in ophthalmology.
\end{abstract}
	
\maketitle

\section{Introduction}
\label{sec:introduction}

Prediction intervals are a useful tool 
for forecasting future observations
coming from the same statistical population
as the sample based on which the intervals are determined.
(see, e.g., ISO standard \textit{ISO 16269-8\/}).
For medical diagnostics, 
prediction intervals
will be determined 
on the calibration stage
on the basis
of a sample of healthy test persons. 
A prediction interval
may then serve as a reference range.
On the testing stage, the diagnostic test
will classify the observation 
for a subject to be examined 
as pathological
if the observation lies outside
the reference range.
(cf., guideline \textit{CLSI EP28:
	Defining, Establishing, and Verifying Reference Intervals 
	in the Clinical Laboratory\/}).

In medical diagnostics,
there are often covariates
like age or body height,
which may have influence on the mean response
and, hence, on the reference range.
Thus, these covariates have to be taken into account
on the calibration stage.
When a model is fitted to the mean response,
whole reference bands may be constructed around the estimated mean response curve.
For common fixed effects regression models,
the computation of reference bands is implemented in standard statistical software,
see, e.g., plots of \textit{individual confidence curves\/} in JMP
(JMP Statistical Discovery LLC, Cary, NC).
It can be noticed that,
besides the location,
the width of the reference range 
will depend on the value of the covariate.
Further,
the width of the reference range
is also influenced by the distribution
of the covariates in the sample of test persons
on the calibration stage.

In some diagnostic experiments,
the test persons may undergo several measurements
as in the perimetry study from ophthalmology
considered in Subsection~\ref{subsec:ex-perimetry},
which motivated our interest in this topic.
These repeated measurements can be made
at various locations,
at several time points,
or under varying conditions.
The corresponding outcomes
can be described by a random coefficient regression model
incorporating the individual subject effects.
This approach will produce reference bands
accounting for the variability between subjects.
In particular, this will have an impact on the width of the reference ranges.

Because the width of the reference ranges
affects the discriminatory power of the diagnostic test,
it is desirable 
to have reference ranges which are as narrow as possible.
When the choice of the values of the covariates is under disposition of the persons
conducting the calibration experiment,
a problem of design optimization arises:
How to choose the settings for the covariates
to minimize the width of the reference ranges?

To our best knowledge,
this design problem has not been explicitly addressed 
in the existing literature so far. 
	To tackle this problem, 
	we introduce a general class of design criteria
	based on the variance function of the mean response
	which generalizes some criteria by \cite{det2}
	for fixed effects models
	to random coefficients regression and beyond.
	This approach differs from other concepts in the theory of
	optimal designs in random coefficients regression models
	discussed in the literature. 
	For example, \cite{ent} consider optimal designs for estimation 
	of the fixed effects (population) parameters. 
	\cite{gla} focus on the prediction of individual random effects
	within the study population
	under the assumption that the fixed effects parameters were known. 
	\cite{pru1} extend this setting by investigating optimal designs for 
	prediction of the random effects within the study population
	when the fixed effects parameters are unknown. 
	In contrast to that, we propose in the present paper a design criterion
	which measures the volume of a reference band 
	for prediction of future observation at subjects from the same population,
	but not from the study group.

The paper is organized as follows.
In Section~\ref{sec:model}, we specify
the random coefficient regression model
considered throughout
and derive the corresponding confidence and reference bands.
In Section~\ref{sec:design}, we embed 
the related problem of design optimization
into the concept of approximate designs
and define a general class of design criteria
which cover performance measures for the width of reference and confidence bands.
In Section~\ref{sec:oc}, we establish an optimality condition
based on the general equivalence theorem for optimal designs.
In Section~\ref{sec:invariance}, we elaborate 
the concept of equivariance and invariance of optimal designs
under the present design criteria.
In Section~\ref*{sec:ex}, we illustrate
the behavior of optimal designs for reference and confidence bands
by two simple examples on linear and quadratic regression
as well as by a case study on a calibration experiment
for diagnostics in ophthalmology.
We conclude the paper by a short discussion
on the results in Section~\ref{sec:discussion}.
Proofs and technical details of estimation in the case study
are deferred to the Appendices~\ref{sec:proofs}
and \ref{sec:aux-example-hillofvision}.

\section{Model}
\label{sec:model}
To describe a calibration experiment 
for generating a reference or a confidence band,
we make use of a linear random coefficient regression model approach.
In such an experiment, repeated observations are taken
at several healthy test persons.
In particular, we suppose 
a common standardized measuring scheme, 
under which all of the test persons 
are observed under identical experimental conditions.
More formally,
for all test persons $i = 1, \ldots, n$,
the same number $m$ of observations $Y_{ij}$
is taken at settings $\x_{j}$, 
$j = 1, \ldots, m$, of the explanatory variables,
which are identical
across the test persons.

On the individual level, 
for each test person $i$,
the functional relation
of the $j$th response $Y_{ij}$
and the corresponding setting $\x_{j}$
is given by
\begin{equation}
	\label{eq:model-individual}
	Y_{ij} = \f(\x_{j})^{\top} \B_{i} + \varepsilon_{ij} \, ,
\end{equation}
$j = 1, \ldots, m$, $i = 1, \ldots, n$,
where $\f(\x) = (f_{1}(\x), \ldots, f_{p}(\x))^{\top}$
and $\B_{i} = (\beta_{i1}, \ldots, \beta_{ip})^{\top}$
are the $p$-dimensional vectors
of regression functions and individual parameters,
respectively,
which constitute the individual mean response function
$\mu_{i}(\x) = \f(\x)^{\top} \B_{i}$.
The observational errors $\varepsilon_{ij}$
are assumed to be uncorrelated and homoscedastic
with common variance $\sigma_{\varepsilon}^{2} > 0$.

On the population level, 
the individual parameters $\B_{i}$ are assumed
to be independent and identically distributed
with population mean $\E(\B_{i}) = \B$
and covariance matrix $\Cov(\B_{i}) = \mathbf{\Sigma}$.
Then the population mean response function is
$\mu(\x) = \f(\x)^{\top} \B$.
Moreover, the individual parameters $\B_{i}$ 
and the observational errors $\varepsilon_{ij}$
are assumed to be statistically independent.
For identifiability of the parameters $\B$ and $\B_{i}$, 
we further suppose a minimal parameterization
of the mean response $\mu(\x)$
such that the components $f_{1}(\x), \ldots, f_{p}(\x)$
of the vector $\f(\x)$ of regression functions 
are linearly independent as functions in $\x$.
Note, however, that the mean response
will not be affected by the particular choice 
of the parameterization.

Denote by $\Y_{i} = (Y_{i1}, \ldots, Y_{im})^{\top}$ 
the vector of all observations taken at subject $i$.
Then the model equation~\eqref{eq:model-individual}
can be written as
\begin{equation*}
	\label{eq:model-ind-vector}
	\Y_{i} = \F \B_{i} + \boldsymbol{\varepsilon}_{i} \, , 
\end{equation*}
where, on the individual level, $\F = (\f(\x_{1}), \ldots, \f(\x_{m}))^{\top}$
is the (per subject) design matrix associated with the settings
$\x_{1}, \ldots, \x_{m}$
and
$\boldsymbol{\varepsilon}_{i} 
	= (\varepsilon_{i1},\ldots,\varepsilon_{im})^{\top}$ 
is the vector of observational errors at subject $i$.
The marginal distribution of $\Y_{i}$
has mean $\E(\Y_{i}) = \F \B$
and covariance matrix 
$\mathbf{V} = \Cov(\Y_{i}) 
	= \sigma_{\varepsilon}^{2} \mathbf{I}_{m} + \F \mathbf{\Sigma} \F^{\top}$,
where $\mathbf{I}_{m}$ denotes the $m$-dimensional identity matrix.

\subsection*{BLUE}
For the present random coefficient regression model
with identical (per subject) design matrices across individuals,
the best linear unbiased estimator 
(BLUE) $\hat{\B}$
of the population parameter $\B$
can be calculated as the average
$\hat{\B} = \frac{1}{n} \sum_{i=1}^{n} \hat{\B}_{i,\mathrm{ind}}$
of the individual least squares estimates
$\hat{\B}_{i,\mathrm{ind}} 
	= (\F^{\top} \F)^{-1} \F^{\top} \Y_{i}$
based on the individual observation $\Y_{i}$
for each subject $i$ only,
as has been pointed out in \cite{ent}.
In particular, this computation of the BLUE
does not involve knowledge or estimation of
the covariance matrix $\mathbf{\Sigma}$
of the random effects.
Further note that for estimability of $\B$,
the settings $\x_{1}, \ldots, \x_{m}$
must be selected in such a way that
the individual (per subject) design matrix $\F$
has full column rank $p$.
According to \cite{ent},
the BLUE $\hat{\B}$ has covariance matrix
\begin{equation}
	\label{eq:cov-betahat}
	\Cov(\hat{\B}) 
		= \frac{1}{n} \left(\F^{\top} \mathbf{V}^{-1} \F\right)^{-1} 
		= \frac{1}{n} \left(\sigma_{\varepsilon}^{2} (\F^{\top} \F)^{-1} 
										+ \mathbf{\Sigma}\right) \, .
\end{equation}
As a  consequence,
the variance
of the BLUE 
$\hat{\mu}(\x) = \f(\x)^{\top} \hat{\B}$
of the population mean response $\mu(\x)$ at $\x$ is
\begin{equation}
	\label{eq:var-mean-response}
	\Var(\hat{\mu}(\x)) 
	= \frac{1}{n} 
		\left(\sigma_{\varepsilon}^{2} \f(\x)^{\top} (\F^{\top} \F)^{-1} \f(\x) 
									+ \f(\x)^{\top} \mathbf{\Sigma} \f(\x)\right) 
		\, .
\end{equation}
Thus, this variance decomposes into  
the fixed effects (per subject) variance function 
$\sigma_{\varepsilon}^{2} \f(\x)^{\top} (\F^{\top} \F)^{-1} \f(\x)$
and the variance 
$\Var(\mu_{i}(\x)) = f(\x)^{\top} \mathbf{\Sigma} \f(\x)$
between the individual response functions 
$\mu_{i}(\x) = \f(\x)^{\top} {\B}_{i}$
evaluated at $\x$.

\subsection*{Confidence band}
For purposes of generating valid  
confidence or reference bands,
we additionally assume henceforward
that the random coefficients $\B_{i}$
and the observational errors $\varepsilon_{ij}$
are normally distributed,
$\B_{i} \sim \mathcal{N}_{p}(\B, \mathbf{\Sigma})$
and
$\varepsilon_{ij} \sim \mathcal{N}(0, \sigma_{\varepsilon}^{2})$.
Then, the BLUE $\hat{\mu}(\x)$
of the population mean response $\mu(\x)$
is normally distributed, too,
and
an $(1 - \alpha) \cdot 100 \, \%$-confidence band 
can be obtained as
\begin{equation}
	\label{eq:conf-band}
	\hat{\mu}(\x) - z_{1 - \alpha/2} \sd(\hat{\mu}(\x))
		\leq \mu(\x) 
		\leq \hat{\mu}(\x) + z_{1 - \alpha/2} \sd(\hat{\mu}(\x))
		\, ,
\end{equation}
where
\begin{equation}
	\label{eq:std-err-mean-response}
	\sd(\hat{\mu}(\x)) 
		= \sqrt{\left(\sigma_{\varepsilon}^{2} \f(\x)^{\top} (\F^{\top} \F)^{-1} \f(\x) 
						+ \f(\x)^{\top} \mathbf{\Sigma} \f(\x)\right) / n}
\end{equation}
is the standard deviation (standard error) of $\hat{\mu}(\x)$
and $z_{1 - \alpha/2}$ denotes the $(1 - \alpha/2)$-quantile
of the standard normal distribution $\mathcal{N}(0, 1)$,
when $\mathbf{\Sigma}$ and $\sigma_{\varepsilon}^{2}$ are known
or $n$ is sufficiently large.

\subsection*{Reference band}
In the context of reference bands,
we are interested in prediction
of an observation $Y_{I}(\x)$ for a further subject $I$
at some setting $\x$
when the subject $I$ comes from the same population
as the test persons.
Then the observation $Y_{I}(\x)$ of subject $I$
will follow the same model
$Y_{I}(\x) = \f(\x)^{\top} \B_{I} + \varepsilon_{I}$
specified in equation~\eqref{eq:model-individual}
as for the test persons,
but with its own random coefficient 
$\B_{I} \sim \mathcal{N}_{p}(\B, \mathbf{\Sigma})$
and observational error
$\varepsilon_{I} \sim \mathcal{N}(0, \sigma_{\varepsilon}^{2})$, 
independent of each other and all $\B_{i}$ and $\varepsilon_{ij}$ before.

Then the best linear unbiased predictor 
$\hat{Y}_{I}(\x)$ of $Y_{I}(\x)$
based on the observations of the calibration experiment
is equal to the estimated mean response
$\hat{\mu}(\x) = \f(\x)^{\top} \hat{\B}$. 
Because $Y_{I}(\x)$ and its prediction $\hat{\mu}(\x)$ 
are independent,
the mean squared error 
of the residual $Y_{I}(\x) - \hat{Y}_{I}(\x)$ becomes
\begin{equation}
	\label{eq:mse-residual-prediction}
	\Cov(Y_{I}(\x) - \hat{Y}_{I}(\x)) 
		= \frac{1}{n} \sigma_{\varepsilon}^{2} \f(\x)^{\top} (\F^{\top} \F)^{-1} \f(\x) 
				+ \frac{n + 1}{n} \f(\x)^{\top} \mathbf{\Sigma} \f(\x) 
				+ \sigma_{\varepsilon}^{2} .
\end{equation}

Similar to the confidence band \eqref{eq:conf-band},
an $(1 - \alpha) \cdot 100 \, \%$-reference band 
can be obtained as
\begin{equation}
	\label{eq:ref-band}
	\hat{\mu}(\x) - z_{1 - \alpha/2} \sd(Y_{I}(\x) - \hat{Y}_{I}(\x))
		\leq Y_{I}(\x)
		\leq \hat{\mu}(\x) + z_{1 - \alpha/2} \sd(Y_{I}(\x) - \hat{Y}_{I}(\x))
	\, ,
\end{equation}
which covers a new observation $Y_{I}(\x)$
with probability $1 - \alpha$,
where
\begin{equation}
	\label{eq:std-dev-residual-prediction}
	\sd(Y_{I}(\x) - \hat{Y}_{I}(\x)) 
		= \sqrt{\left(\sigma_{\varepsilon}^{2} \f(\x)^{\top} (\F^{\top} \F)^{-1} \f(\x) 
						+ (n + 1) \f(\x)^{\top} \mathbf{\Sigma} \f(\x)
						+ n \sigma_{\varepsilon}^{2}\right) / n}
\end{equation}
is the standard deviation 
of the residual $Y_{I}(\x) - \hat{Y}_{I}(\x)$.

Such a $(1 - \alpha) \cdot 100 \, \%$-reference band 
can be used in medical diagnostics as follows:
An observation $Y_{I}(\x)$ 
of a person $I$
will be classified as pathological
when $Y_{I}(\x)$ lies outside
the reference band,
and it will be considered to be without pathological findings
when $Y_{I}(\x)$ lies within
the reference band.
This procedure results in a 
specificity of $(1 - \alpha) \cdot 100 \, \%$
of correctly classifying a healthy person
or, equivalently,
in a probability of, at most,
$\alpha \cdot 100 \, \%$ for a false detection.

While 
the specificity
of a correct classification of an observation
at a healthy subject
is specified by the prediction level $1 - \alpha$,
the reference band should be as narrow as possible
in order to obtain a high 
sensitivity
for a correct detection of a pathological deviation.
Hence, the settings $\x_{1}, \ldots, \x_{m}$
of the calibration experiment should be chosen
to minimize the width of the reference band.

\section{Design}
\label{sec:design} 
The experimental settings
$\x_{1}, \ldots, \x_{m}$
may be selected from a design region $\XX$
of potential settings. 
The particular arrangement 
$(\x_{1}, \ldots, \x_{m})$
of the settings
is the design of the experiment.
These settings
should be chosen to optimize 
the quality of the experiment,
which typically will be measured 
in terms of
the covariance matrix  
$\Cov(\hat{\B})$
of the parameter estimator $\hat{\B}$ of $\B$.
By equation~\eqref{eq:cov-betahat},
this covariance matrix  
$\Cov(\hat{\B})$
depends on the settings $\x_{1}, \ldots, \x_{m}$
only through the moment matrix
\begin{equation}
	\label{eq:moment-matrix-exact}
	\M(\x_{1}, \ldots, \x_{m}) 
	= \F^{\top} \F
	= \sum_{j=1}^{m} \f(\x_{j}) \f(\x_{j})^{\top} .
\end{equation}
Note that $\M(\x_{1}, \ldots, \x_{m})$ is the (per subject) 
information matrix in the corresponding fixed effects model.

Let $\x_{1}, \ldots, \x_{\ell}$, say, denote
the mutually distinct settings 
out of $\x_{1}, \ldots, \x_{m}$,
and let $m_{1}, \ldots, m_{\ell}$, 
$\sum_{j=1}^{\ell} m_{j} = m$,
be their corresponding frequencies of occurrence
in the design $\x_{1}, \ldots, \x_{m}$.
Then the moment matrix~\eqref{eq:moment-matrix-exact}
can be written as
$\M(\x_{1}, \ldots, \x_{m}) 
	= \sum_{j=1}^{\ell} m_{j} \f(\x_{j}) \f(\x_{j})^{\top}$.
 
As discrete optimization over the $m$-tuples
$(\x_{1}, \ldots, \x_{m})$
of exact designs
is too difficult, we may relax 
the integer condition on the frequencies 
and consider 
approximate designs
in the spirit of \cite{kie59jrssb}, 
see \citet[ch.~3]{sil}.
Such an approximate design
\begin{equation}
	\label{eq:approx-design}
	\xi
	= \begin{pmatrix}
		\x_{1} & \cdots & \x_{\ell}
		\\
		w_{1} & \cdots & w_{\ell}
	\end{pmatrix}
\end{equation}
is characterized by 
$\ell$ mutually distinct settings 
$\x_{1}, \ldots, \x_{\ell} \in \XX$
and corresponding proportions  
$w_{1}, \ldots, w_{\ell} > 0$,
$\sum_{j=1}^{\ell} w_{j} = 1$,
and the standardized (per observation) moment matrix
is defined by
\begin{equation}
	\label{eq:moment-matrix-approximate}
	\M(\xi) = \sum_{j=1}^{\ell} w_{j} \f(\x_{j}) \f(\x_{j})^{\top} \, .
\end{equation}
Thus, 
when $\xi$ represents 
an exact design
$(\x_{1}, \ldots, \x_{m})$
such that $w_{j} = m_{j} / m$,
we have
$\M(\xi) = \frac{1}{m} \M(\x_{1}, \ldots, \x_{m})$.
Hence, the performance measures 
for the confidence and reference bands
based on exact designs can be properly embedded 
into the context of approximate designs.

\subsection*{Design criteria}
We introduce a more general class of
$\Phi_{a, q, \nu}$-criteria,
where $\Phi_{a, q, \nu}(\xi)$ is the
$\nu$-integrated $q$th power 
of the fixed effects variance function
$\f(\x)^{\top} \M(\xi)^{-1} \f(\x)$
amended by a supplementary term $a(\x)$
which does not depend on the design $\xi$.

\begin{definition}
	\label{def:phi-a-q-nu-criterion}
	Let the design region $\XX$ be compact, 
	the regression function $\f(\x)$ continuous, 
	$a(\x)$ a nonnegative continuous function, 
	$q$ a positive real number, 
	and $\nu$ a finite measure
	with finite support.
	Then the $\Phi_{a, q, \nu}$-criterion
	is defined by
	\begin{equation}
		\label{eq:criterion}
		\Phi_{a, q, \nu}(\xi) 
			= \int \left(\f(\x)^{\top} \M(\xi)^{-} \f(\x) + a(\x)\right)^{q} 
					\nu(\diff \x)
	\end{equation}
	when $\mu(\x) = \f(\x)^{\top} \B$ is identifiable under $\xi$
	for $\nu$-almost all $\x$,
	and $\Phi_{a, q, \nu}(\xi) = \infty$ otherwise.  
\end{definition}

Note that $\mathbf{c}^{\top} \B$ is called identifiable under $\xi$
if $\mathbf{c}$ lies in the image of $\M(\xi)$
and, hence, $\mathbf{c}^{\top} \M(\xi)^{-} \mathbf{c}$
does not depend on the particular choice
of the generalized inverse $\M(\xi)^{-}$ 
of the information matrix $\M(\xi)$. 
In the context of 
integrated mean squared error, when $q = 1$,
or reference and confidence bands, when $q = 1/2$, 
the region of interest is typically, but not necessarily
equal to the design region $\XX$,
and the weighting measure $\nu$
is uniform on $\XX$ (see below).
In this situation, the $\Phi_{a, q, \nu}$-criterion
$\Phi_{a, q, \nu}(\xi)$ is finite 
if and only if
the information matrix $\M(\xi)$ is nonsingular.

An approximate design $\xi^{*}$
will be called $\Phi_{a, q, \nu}$-optimal 
if it minimizes $\Phi_{a, q, \nu}(\xi)$
over the set of all approximate designs.
The optimal settings and weights 
of the $\Phi_{a, q, \nu}$-optimal design $\xi^{*}$
will be denoted by $\x_{j}^{*}$
and $w_{j}^{*}$, respectively.

The assumptions of $\XX$ being compact
and $\f(\x)$ being continuous
imposed in Definition~\ref{def:phi-a-q-nu-criterion}
are common in the literature on optimal approximate designs
and ensure that the set of information matrices $\M(\xi)$
is a compact set.
Together with the other conditions,
this implies the existence of a
$\Phi_{a, q, \nu}$-optimal design.

\begin{remark}
	\label{rem:dette-obrien-I_L}
	The class of $\Phi_{a, q, \nu}$-criteria
	covers the $I_{L}$-criteria proposed by
	\cite{det2}
	based on the variance function
	in the fixed effects model
	when the supplementary term $a$ vanishes
	($a(\x) \equiv 0$) and $q = L$.
	\hfill $\Box$
\end{remark}
	
\begin{remark}
	\label{rem:limiting-criteria}
	As indicated in \cite{det2}
	for their $I_{L}$-criteria,
	the present $\Phi_{a, q, \nu}$-criteria
	may be extended to the limiting cases $q = 0$ and $q = \infty$
	as
	\[
		\Phi_{a, 0, \nu}(\xi) 
			= \int \log\left(\f(\x)^{\top} \M(\xi)^{-} \f(\x) + a(\x)\right) 
				\nu(\diff \x)
	\]
	and
	\[
		\Phi_{a, \infty, \nu}(\xi) 
			= \sup_{\x \in \supp(\nu)} 
				\left(\f(\x)^{\top} \M(\xi)^{-} \f(\x) + a(\x)\right)
	\]
	respectively.
	\hfill $\Box$
\end{remark}

\begin{remark}
	\label{rem:imse-q1}
	When $q = 1$,
	the supplementary term $a(\x)$
	is immaterial for design optimization as
	$\Phi_{a, 1, \nu}(\xi) = \Phi_{0, 1, \nu}(\xi) + c$,
	where $c = \int a(\x) \nu(\diff \x)$
	is a constant term not depending on the design $\xi$.
	Hence, the $\Phi_{0, 1, \nu}$-optimal design 
	which minimizes the integrated mean squared error 
	$\frac{\sigma_{\varepsilon}^{2}}{nm} 
	\int \f(\x)^{\top} \M(\xi)^{-1} \f(\x) \nu(\diff \x)$
	in the fixed effects only model
	with respect to the weighting measure $\nu$
	is $\Phi_{a, 1, \nu}$-optimal for any supplementary function $a$.
	In particular, the $\Phi_{0, 1, \nu}$-optimal design 
	minimizes also
	the integrated mean squared error 
	$\frac{\sigma_{\varepsilon}^{2}}{nm}
	\int \left(\f(\x)^{\top} \M(\xi)^{-1} \f(\x) 
	+ m \f(\x)^{\top} \D \f(\x)\right) \nu(\diff \x)$
	in the random coefficient regression model
	for any dispersion matrix $\mathbf{\Sigma}$.
	\hfill $\Box$
\end{remark}

\subsection*{Random coefficient model}
For standardization of the design criteria
in terms of the per observation moment matrix $\M(\xi)$
in the random coefficient regression setup,
we utilize the intra-individual covariance ratio 
$\D = \mathbf{\Sigma} / \sigma_{\varepsilon}^{2}$
which relates the variability of the random effects $\B_{i}$
to the variance of the observational errors $\varepsilon_{ij}$.

In the random coefficient regression model,
the variance of the estimator $\hat{\mu}(\x)$
of the mean response $\mu(\x)$
can be written as 
\begin{equation}
	\Var(\hat{\mu}(\x)) 
	= \frac{\sigma_{\varepsilon}^{2}}{n m} 
			\left(\f(\x)^{\top} \M(\xi)^{-1} \f(\x) 
						+ m \f(\x)^{\top} \D \f(\x)\right)
\end{equation}
by equation~\eqref{eq:var-mean-response}.
Hence, the integrated mean squared error ($\mathrm{IMSE}$)
$\int \Var(\hat{\mu}(\x)) \nu(\diff \x)$
can be identified as
\begin{equation}
	\label{eq:imse}
	\int \Var(\hat{\mu}(\x)) \nu(\diff \x)
	= \frac{\sigma_{\varepsilon}^{2}}{n m} \Phi_{a, 1, \nu}(\xi) \, ,
\end{equation}
where the supplementary term
$a(\x) = m \f(\x)^{\top} \D \f(\x)$
is the standardized variance of the
individual response.
Thus, minimization of the integrated mean squared error 
is the same as 
to find the $\Phi_{a, 1, \nu}$-optimal design $\xi^{*}$.
The variance structure of the random effects
comes into the criterion only through the
intra-individual covariance ratio $\D$.

\subsection*{Reference band}
The quality of a reference band
may be measured in terms of its
volume (area) 
\begin{equation}
	\label{eq:ref-band-volume}
	\int 2 \, z_{1 - \alpha/2} \, \sd(Y_{I}(\x) - \hat{Y}_{I}(\x)) \, \nu(\diff \x)
		= \frac{2 \, z_{1 - \alpha/2} \, \sigma_{\varepsilon}}{\sqrt{n m}} \, 
			\Phi_{a, 1/2, \nu}
\end{equation}
between the upper and lower reference curve
(see \eqref{eq:ref-band} and \eqref{eq:std-dev-residual-prediction}),
where $a(\x) = (n + 1) m \, \f(\x)^{\top} \D \f(\x) + n m$
and $\nu$ is some measure of interest,
typically uniform on the design region $\XX$.

\subsection*{Confidence band}
Similarly, the quality of a confidence band
may be measured in terms of its
volume 
\begin{equation}
	\label{eq:conf-band-volume}
	\int 2 \, z_{1 - \alpha/2} \, \sd(\hat{\mu}(\x)) \, \nu(\diff \x)
		= \frac{2 \, z_{1 - \alpha/2} \, \sigma_{\varepsilon}}{\sqrt{n m}} \, 
	\Phi_{a, 1/2, \nu}
\end{equation}
between the upper and lower confidence curve
(see \eqref{eq:conf-band} and \eqref{eq:std-err-mean-response}),
where now $a(\x) = m \, \f(\x)^{\top} \D \f(\x)$
and again $\nu$ is some measure of interest.

\subsection*{Fixed effects model}
In the model with only fixed effects, 
we may formally let $\mathbf{\Sigma} = \mathbf{0}$
in the formulas~\eqref{eq:ref-band-volume} and \eqref{eq:conf-band-volume}
for the volume of the reference and confidence band, respectively,
and the terms including the intra-individual covariance ratio $\D$ vanishes.

\subsection*{Supplementary term}
The particular representation of the supplementary term $a(\x)$
is collected in Table~\ref{tab:add-function}
for the reference and confidence band
both in the fixed effects only 
and the random coefficient regression model.

\begin{table}[htb!]
	\caption{Supplementary term $a(\x)$}
	\label{tab:add-function}
	\begin{tabular}{l|ccc}
		& confidence band 
		&& reference band 
		\\
		\hline
		\\[-3mm]
		fixed effects 
			& $0$ 
			&& $n m$ 
		\\[1mm]
		random coefficients
			& $m \, \f(\x)^{\top} \D \f(\x)$ 
			&& $(n + 1) m \, \f(\x)^{\top} \D \f(\x) + n m$ 
	\end{tabular}
\end{table}

\section{Optimality}
\label{sec:oc} 

To make use of the results from approximate design theory 
(e.g., \cite{kie}, and \cite{sil}, chapter~3) 
and to formulate optimality conditions, 
we verify the convexity of the design criteria.

\begin{lemma}
	\label{lem:convex} 
	For every nonnegative function $a$,
	positive number $q$, 
	and finite measure $\nu$,
	the $\Phi_{a, q, \nu}$-criterion is convex in $\xi$. 
\end{lemma}

Since the design criteria $\Phi_{a, q, \nu}$ are convex and differentiable, 
optimality conditions can be stated
based on the (directional) derivatives of the criteria
\citep[see, e.g.,][]{whi}.
Then by Whittle's general equivalence theorem 
we obtain the following optimality condition.

\begin{theorem}
	\label{thm:toc}  
	Let $\xi^{*}$ be an approximate design 
	with nonsingular information matrix $\M(\xi^{*})$.
	Then $\xi^{*}$ is 
	$\Phi_{a, q, \nu}$-optimal if and only if 
	\begin{eqnarray}
		\label{eq:oc}
		&&	
		\int \left(\f(\z)^{\top} \M(\xi^{*})^{-1} \f(\z) + a(\z)\right)^{q-1}
			\left(\f(\z)^{\top} \M(\xi^{*})^{-1} \f(\x)\right)^{2} \nu(\diff \z) 
			\nonumber
		\\
		&&
		\qquad \leq 
			\int \left(\f(\z)^{\top} \M(\xi^{*})^{-1} \f(\z) + a(\z)\right)^{q-1}
			\f(\z)^{\top} \M(\xi^{*})^{-1} \f(\z) \, \nu(\diff \z) 
	\end{eqnarray}	
	for all $\x \in \XX$.

	Moreover, when $\xi^{*}$ is $\Phi_{a, q, \nu}$-optimal,
	equality holds in \eqref{eq:oc}
	for every support point $\x_{j}^{*}$ of $\xi^{*}$ 
	with positive weight $w_{j}^{*}$.
\end{theorem}

As common in the theory of optimal experimental design,
we call the left hand side of the condition~\eqref{eq:oc}
the \textit{sensitivity function\/}
of the design with respect to the design criterion.

For $a(\x)=0$, 
the optimality condition~\eqref{eq:oc} of Theorem~\ref{thm:toc} 
coincides with that for the $I_{L}$-criterion 
stated in \cite{det2} when $L = q$. 

For $q = 1$, we recover the optimality condition
\[
	\f(\x)^{\top} \M(\xi^{*})^{-1} 
		\int \f(\z) \f(\z)^{\top} \nu(\diff \z) \,
		\M(\xi^{*})^{-1} \f(\x)
	\leq 
	\trace\left(\M(\xi^{*})^{-1} \int \f(\z) \f(\z)^{\top} \nu(\diff \z)\right) 
\]
of the integrated mean squared error criterion
\cite[see][]{kie},
which reflects that optimality with respect to the $\Phi_{a, 1, \nu}$-criterion
does not involve the supplementary term $a(\x)$, see Remark~\ref{rem:imse-q1}.
 
For $q = 1/2$,
the optimality conditions 
relevant for the reference and confidence bands
may be written as
\begin{eqnarray}
	\label{eq:oc-q05}
	&&
	\f(\x)^{\top} \M(\xi^{*})^{-1} 
		\int \frac{\f(\z) \f(\z)^{\top}}
			{\sqrt{\f(\z)^{\top} \M(\xi^{*})^{-1} \f(\z) + a(\z)}} \, 
			\nu(\diff \z) \,
		\M(\xi^{*})^{-1} \f(\x) 
			\nonumber
	\\
	&&
	\qquad \leq 
	\trace\left(\M(\xi^{*})^{-1} 
		\int \frac{\f(\z) \f(\z)^{\top}}
			{\sqrt{\f(\z)^{\top} \M(\xi^{*})^{-1} \f(\z) + a(\z)}} \, 
			\nu(\diff \z)
		\right)
\end{eqnarray}

\section{Equivariance and Invariance}
\label{sec:invariance}
The optimality condition~\eqref{eq:oc}
may be used to obtain analytical results 
on the structure of the optimal designs
(see Examples in Section~\ref{sec:ex} below).
A further characterization of the optimal design structure
may be obtained by symmetry considerations
based on invariance properties
\cite[see, e.g.,][Section~3.2]{schw}.

\subsection*{Equivariance}
For the concept of equivariance,
consider a one-to-one transformation $\g$ 
which maps the design region $\XX$ 
onto its image $\g(\XX) = \{\g(\x); \, \x \in \XX\}$
and which is compatible with the regression function $\f$
in the sense that
$\f$ is linearly equivariant with respect to $\g$,
i.e.,
there exists a nonsingular $p \times p$ matrix $\Q_{\g}$ 
such that $\f(\g(\x)) = \Q_{\g} \f(\x)$ for all $\x \in \XX$.

Let the approximate design $\xi$ 
be defined as in \eqref{eq:approx-design}.
Then the transformed design
\begin{equation}
	\label{eq:xig}
	\xi^{\g}
	= \begin{pmatrix}
		\g(\x_{1}) & \cdots & \g(\x_{\ell})
		\\
		w_{1} & \cdots & w_{\ell}
	\end{pmatrix}
\end{equation}
on $\g(\XX)$ may be considered as the measure theoretic image
of $\xi$ under the transformation $\g$.
For the model on $\g(\XX)$
defined by the regression function $\f$ on $\g(\XX)$,
the information matrix
$\M(\xi^{\g})$ of the transformed design 
$\xi^{\g}$ is related to 
$\M(\xi)$ by
\[
	\M(\xi^{\g}) 
		= \sum_{j=1}^{\ell} w_{j} \f(\g(\x_{j})) \f(\g(\x_{j}))^{\top}
		= \Q_{\g} \M(\xi) \Q_{\g}^{\top} .
\]
As a consequence,
the values of the variance function
$\f(\g(\x))^{\top} \M(\xi^{\g})^{-1} \f(\g(\x))
	= \f(\x)^{\top} \M(\xi)^{-1} \f(\x)$
remain unchanged under the transformation $\g$.
This is in accordance with the fact
that the variance of the estimated mean response $\hat{\mu}(\x)$
is not affected by reparameterization of the model.

In order to relate design criteria
on the original and on the transformed design region
$\XX$ and $\g(\XX)$, respectively,
we further consider
the measure theoretic image of the weighting measure $\nu$ 
under the mapping $\g$
and introduce the transformed
supplementary function
$a_{\g}(\z) = a(\g^{-1}(\z))$
such that
$a_{\g}(\g(\x)) = a(\x)$.
Then we obtain
for the transformed criterion $\Phi_{a_{\g}, q, \nu^{\g}}$ that
\begin{eqnarray}
	\label{eq:transformed-criterion}
	\Phi_{a_{\g}, q, \nu^{\g}}(\xi^{\g}) 
	& = &
	\int 
		\left(\f(\z)^{\top} \M(\xi^{\g})^{-1} \f(\z) + a_{\g}(\z)\right)^{q} 
		\nu^{\g}(\diff \z)
	\nonumber
	\\
	& = &
	\int 
		\left(\f(\g(\x))^{\top} \M(\xi^{\g})^{-1} \f(\g(\x)) + 
				a_{\g}(\g(\x))\right)^{q} 
		\nu(\diff \x)
	\ = \ 
	\Phi_{a, q, \nu}(\xi) \, .
\end{eqnarray}
The value of the criterion function is not affected by this joint transformation,
and the optimal design will be transformed accordingly.

\begin{lemma}
	\label{lem:opt-transformed-design}
	If $\xi^{*}$ is $\Phi_{a, q, \nu}$-optimal on $\XX$,
	then its image $\left(\xi^{*}\right)^{\g}$ 
	is $\Phi_{a_{\g}, q, \nu^{\g}}$-optimal on $\g(\XX)$.
\end{lemma}

For the supplementary term $a(\x)$ of the form
$a(\x) = a_{1} \f(\x)^{\top} \D \f(\x) + a_{0}$
displayed in Table~\ref{tab:add-function},
we obtain its transformation
$a_{\g}(\z)
	= a_{1} \f(\z)^{\top} \D_{\g} \f(\z) + a_{0}$,
where $\D_{\g} = \Q_{\g}^{-\top} \D \Q_{\g}^{-1}$ 
is the transformed covariance ratio under $\g$
and 
$\Q_{\g}^{-\top}$
denotes the inverse of $\Q_{\g}^{\top}$.

In particular, in the case of a model
in which, at most, the intercept may be random,
the supplementary term is constant, $a(\x) \equiv c$.
This property will be inherited by the transformation $\g$
at which $a_{\g}(\x) \equiv c$.

\subsection*{Invariance}
For making use of the concept of invariance,
we consider a group $\G$ of transformations $\g$
which map $\XX$ onto itself, $\g(\XX) = \XX$, 
and for which $\f$ is linearly equivariant with respect to 
every $\g \in \G$.
If further $a_{\g} = a$ and $\nu^{\g} = \nu$ for all $\g \in \G$,
then $\Phi_{a, q, \nu}$ is invariant
with respect to $\G$,
i.e., $\Phi_{a, q, \nu}(\xi^{\g}) = \Phi_{a, q, \nu}(\xi)$ for all $\g \in \G$.

Moreover, by Lemma~\ref{lem:convex}, 
the $\Phi_{a, q, \nu}$-criterion is convex in $\xi$.
When $\G$ is a finite group,
denote by $\bar{\xi} = \frac{1}{|\G|} \sum_{\g \in \G} \xi^{\g}$ 
the symmetrization of a design $\xi$ with respect to the group $\G$.
Then any design $\xi$ may be improved upon
by its symmetrization.

\begin{theorem}
	\label{thm:symmetrization}
	Let $\G$ be a group of transformations $\g$
	such that $\f$ is linearly equivariant
	with respect to $\G$,
	$a_{\g} = a$ and $\nu^{\g} = \nu$ for all $\g \in \G$.
	Then, for every design $\xi$, 
	\begin{equation}
		\label{eq:symmetrization}
		\Phi_{a, q, \nu}(\bar{\xi}) \leq \Phi_{a, q, \nu}(\xi) \, ,
	\end{equation}
	where $\bar{\xi}$ is the symmetrization 
	of $\xi$ with respect to $\G$.
\end{theorem}

Further, 
a design $\xi$ is invariant with respect to $\G$
when $\xi^{\g} = \xi$ for all $\g \in \G$.
In particular, any symmetrized design $\bar{\xi}$ is invariant.
Thus, by Theorem~\ref{thm:symmetrization},
the set of invariant designs
constitutes an essentially complete class
with respect to any invariant $\Phi_{a, q, \nu}$-criterion,
and the search for a $\Phi_{a, q, \nu}$-optimal 
design may be confined to invariant designs.

For a supplementary term of the form
$a(\x) = a_{1} \f(\x)^{\top} \D \f(\x) + a_{0}$,
it suffices for $a_{\g} = a$ to hold
that the dispersion matrix $\mathbf{\Sigma}$
is invariant with respect to $\G$,
i.e., $\mathbf{\Sigma} = \Q_{\g}^{\top} \mathbf{\Sigma} \Q_{\g}$ 
for all $\g \in \G$.

\section{Examples}
\label{sec:ex}
In this section,
we start with two basic random coefficient regression models
in Subsections~\ref{subsec:ex-lin-reg}
and \ref{subsec:ex-quadratic}
to illustrate the general concepts
presented in the preceding sections. 
Thereafter, we elaborate a more complex model
in Subsection~\ref{subsec:ex-perimetry}
arising from a calibration experiment
for a diagnostic test in ophthalmology
which originally motivated our interest
in optimal design for reference bands.

\subsection*{Numerical Optimization}
For those models where no analytical solutions are available, 
approximately optimal designs will be computed numerically 
by straightforward minimization of the criterion $\Phi_{a, q, \nu}(\xi)$. 
We consider polynomial models of degree $p - 1$
on a one-dimensional interval, 
which involve $p$ parameters.
Based on the analytical results of the equivalence theorem,
the optimal designs are minimally supported with $p$ support points 
which include both endpoints of the interval.
The remaining $p-2$ support points 
and all design weights are treated as optimization variables.
The optimization problem is solved 
by the quasi-Newton algorithm \texttt{L-BFGS-B} 
implemented in the function \texttt{optim} in \texttt{R}
\citep{rcore}. 

To ensure that all iterates correspond to admissible approximate designs, 
the optimization is performed over an unconstrained parameter space. 
The interior support points are represented through a monotone transformation 
that preserves their ordering within the design interval, 
while the design weights are represented by a softmax transformation, 
guaranteeing non-negativity and unit sum. 
For each candidate design, the information matrix is constructed 
and the criterion value is evaluated by numerical integration 
using the function \texttt{integrate}.

The obtained solutions are subsequently verified 
using the equivalence theorem (Theorem~\ref{thm:toc}) 
by evaluating the sensitivity function 
on a dense grid over the design space. 
In all examples considered in this paper, 
the sensitivity function attained its maximum 
at the support points of the computed designs, 
indicating a numerical proof of optimality.
\hfill
$\Box$

\subsection{Linear regression}
\label{subsec:ex-lin-reg}
As an introductory example,
we consider the common linear regression model
$Y_{ij} = \beta_{i1} + \beta_{i2} x_{j} + \varepsilon_{ij}$
with potential random intercepts $\beta_{i1}$
and random slopes $\beta_{i2}$
on a finite interval $\XX = [x_{\min}, x_{\max}] \subset \mathbb{R}$.
There, the regression function $\f$
is given by $\f(x) = (1, x)^{\top}$. 

In this situation, the sensitivity function 
on the left hand side of the
optimality condition \eqref{eq:oc} in Theorem~\ref{thm:toc} 
is a quadratic function in $x$ with positive leading term. 
By the last statement in Theorem~\ref{thm:toc}, 
designs which are $\Phi_{a, q, \nu}$-optimal are concentrated 
on the endpoints $x_{\min}$ and $x_{\max}$
of the design region $\XX$.
Thus, any $\Phi_{a, q, \nu}$-optimal design $\xi^{*}$
has the form
\begin{equation}
	\label{eq:od-linreg}
	\xi_{w} 
		= \begin{pmatrix} 
			x_{\min} & x_{\max} 
			\\ 
			1 - w & w 
		\end{pmatrix} 
\end{equation}
with optimal weight $w^{*}$ 
to be determined.

When the design region $\XX$,
the supplementary term $a$,
and the weighting measure $\nu$ 
are symmetric,
i.e., $x_{\min} = - x_{\max}$,
$a(-x) = a(x)$,
and $\nu(-B) = \nu(B)$,
then the weight 
$w^{*} = 1 - w^{*} = 1/2$
is $\Phi_{a, q, \nu}$-optimal
by invariance considerations 
with respect to the sign change
transformation $g(x) = -x$
with transformation matrix $\mathbf{Q}_{g} =\diag(1, -1)$.
In particular,
$\nu$ is symmetric
when $\nu$ is uniform on 
the symmetric design region $\XX$,
and the supplementary term $a$
of the form $a(x) = a_{1} \f(x)^{\top} \D \f(x) + a_{0}$
is symmetric,
when the covariance matrix $\mathbf{\Sigma}$
of the random effects
and, hence, the covariance ratio $\D$ 
is diagonal, $\D = \diag(d_{1}, d_{2})$.
Under these conditions, 
the symmetric design $\xi_{1/2}$, 
which assigns equal weights 
$w^{*} = 1 - w^{*} = 1/2$ 
to the endpoints of the interval, 
is optimal.

By equivariance with respect to
linear transformations of the form
$g(x) = c_{1} + c_{2} x$
the design $\xi_{1/2}$
remains optimal 
even on non-symmetric design regions
when there is only a random intercept,
i.e., $a(x) \equiv c$
(see Lemma~\ref{lem:opt-transformed-design}).

\begin{figure}
	\centering
	\includegraphics[width=0.45\textwidth]{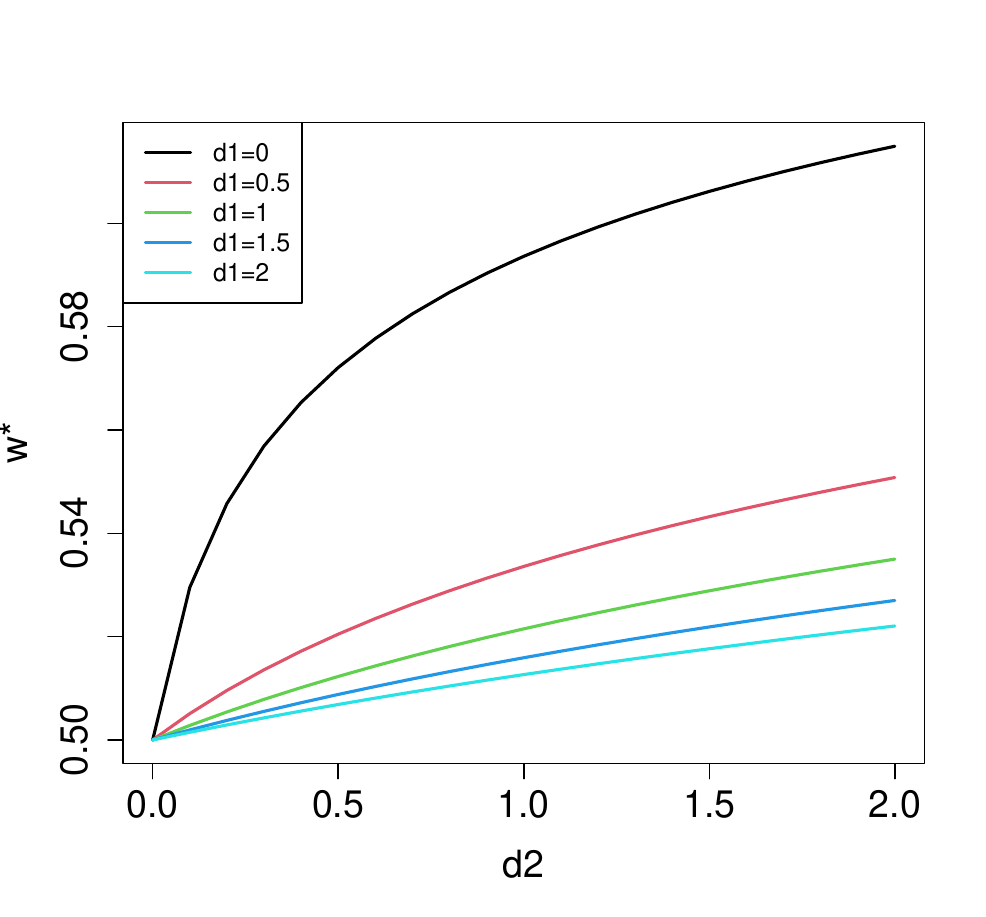}
	\hspace{5mm}
	\includegraphics[width=0.45\textwidth]{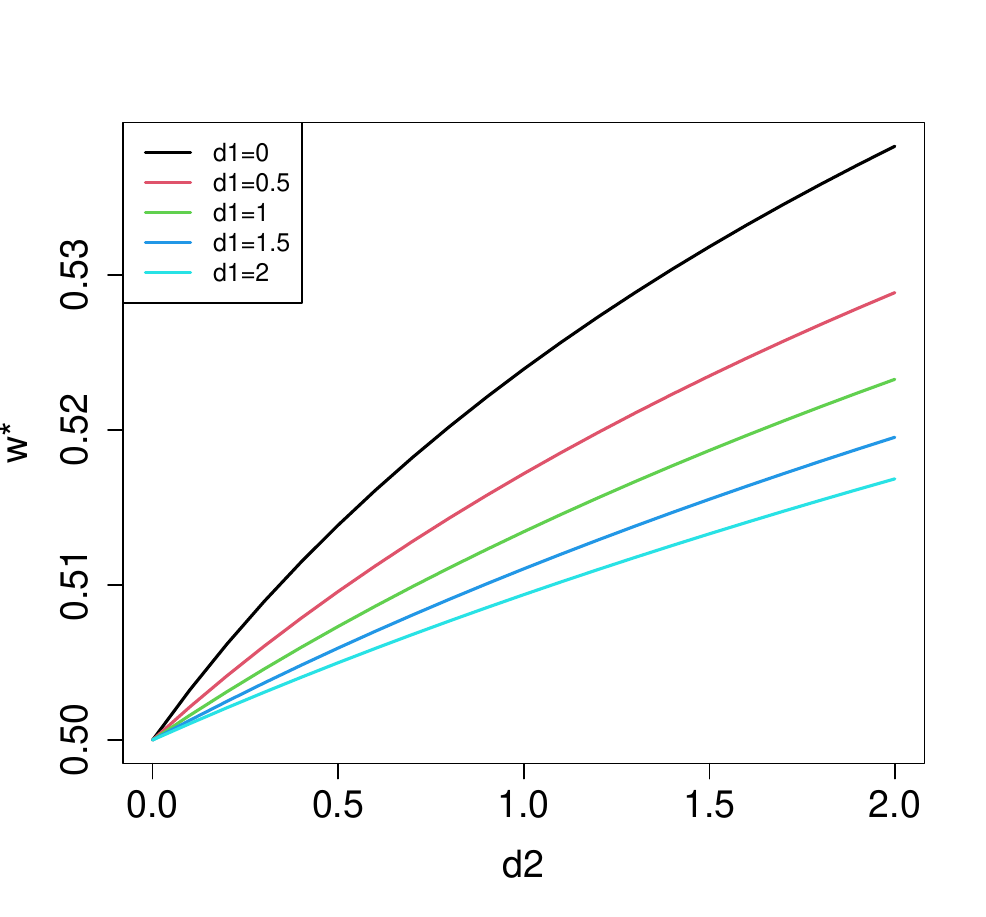}
	\caption{Optimal weight $w^{*}$
		in linear regression 
		for confidence bands (left)
		and reference bands (right)}
	\label{fig:ex-lin-reg}
\end{figure}

In all other cases, the optimal design can be determined numerically. 
For example, 
when the design region $\XX = [0,1]$
is the standard unit interval, 
the covariance ratio $\D = \diag(d_{1}, d_{2})$ is diagonal, 
then the optimal weight $w^{*}$ depends 
on the values $d_{1}$ and $d_{2}$ of the variance ratios 
for the random intercept and the random slope, respectively. 
This is depicted in Figure~\ref{fig:ex-lin-reg}
for $n = 12$ and $m = 20$.
The plots reflect that the optimal weight $w^{*}$ is $1/2$
in the case of random intercepts only ($d_{2} = 0$).
For both confidence and reference bands,
the optimal weight increases in the variance ratio $d_{2}$ of the random slopes
when the variance ratio $d_{1}$ of the random intercept is held fixed,
and it decreases in $d_{1}$ 
when $d_{2}$ is fixed.
This behavior is less pronounced for reference bands than for confidence bands.
In general, the optimal weight tends to become larger
with increasing (variance) ratio $a(x_{\max}) / a(x_{\min})$
of the supplementary term.
\hfill
$\Box$

The next example shows that, 
even in the situation of random intercepts only,
the optimal designs are affected by the size of the variance.

\subsection{Quadratic regression}
\label{subsec:ex-quadratic}
\begin{figure}
	\centering
	\includegraphics[width=0.45\textwidth]{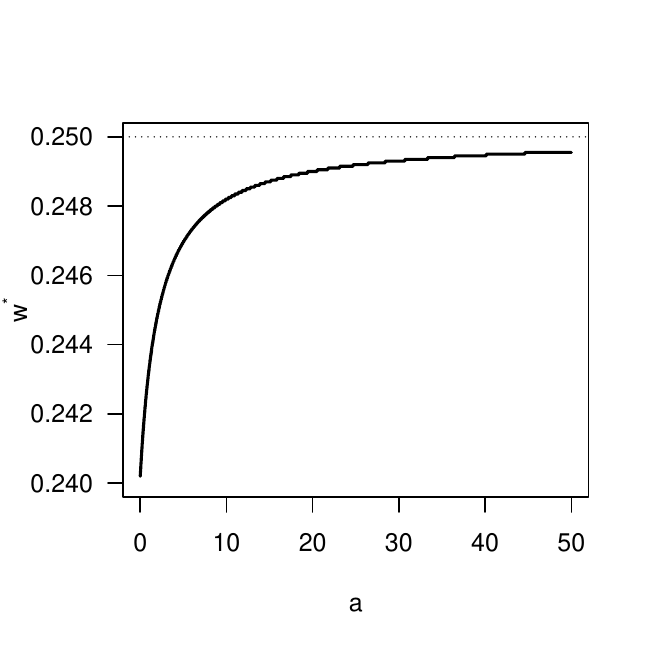}
	\hspace{5mm}
	\includegraphics[width=0.45\textwidth]{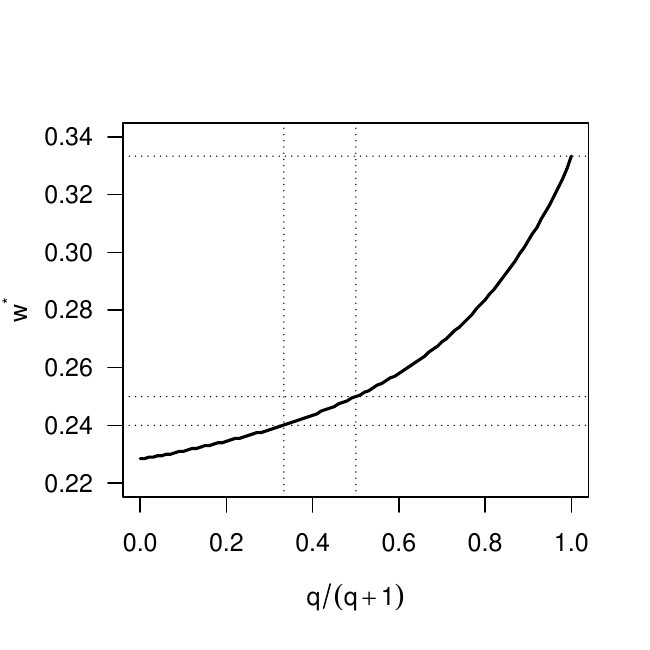}
	\caption{Optimal weight $w^{*}$ 
		in quadratic regression, $q = 1/2$ (left), $a = 0$ (right)}
	\label{fig:ex-quad-reg-intercept}
\end{figure}

We consider quadratic regression 
$Y_{ij} = \beta_{i1} + \beta_{i2} x_{j} + \beta_{i3} x_{j}^{2} + \varepsilon_{ij}$
with potential random coefficients $\beta_{ik}$
on the symmetric unit interval $\XX = [- 1, 1]$,
a diagonal covariance ratio $\D$, 
and the uniform weighting measure $\nu$ on $\XX$.
Then the sensitivity function is a polynomial of degree four
with positive leading term.
Hence, by the equivalence theorem (Theorem~\ref{thm:toc}) 
and invariance with respect to sign change (Theorem~\ref{thm:symmetrization}),
every $\Phi_{a, q, \nu}$-optimal design is of the form
\begin{equation}
	\label{eq:od-quad2}
	\xi_{w} 
		= \begin{pmatrix} 
			-1 & 0 & 1 
			\\ 
			w & 1 - 2 w & w 
		\end{pmatrix} \, ,
\end{equation}
and $w$ has to be optimized.
This particularly applies 
when only the intercepts are random
and, hence, the supplementary term $a(x) \equiv a$
is constant in $x$.
In contrast to the situation in linear regression
(Subsection~\ref{subsec:ex-lin-reg}),
the optimal weight $w^{*}$ may depend on the size of $a$.
This is illustrated in the left panel of Figure~\ref{fig:ex-quad-reg-intercept}
in the case $q = 1/2$, which is relevant for reference and confidence bands.
There, the optimal weight $w^{*}$ is increasing in $a$
and tends to the $\mathrm{IMSE}$-optimal value $1/4$
when $a$ gets large.
This limiting behavior may be explained 
by approximation of
$2 \left(\sqrt{a} \, \Phi_{a, 1/2, \nu}(\xi) - a\right)$
by $\Phi_{0, 1, \nu}(\xi)$
for $a \to \infty$
via Taylor expansion.

In the right panel of Figure~\ref{fig:ex-quad-reg-intercept},
we illustrate the dependence of $w^{*}$
on the power $q$ when $a$ is equal to zero.
Then, the optimal weight increases in $q$
from about $0.23$ at $q = 0$
to $w^{*} = 1/3$ for $G$-optimality ($q = \infty$).
The cases $q = 1/2$ and $q = 1$,
which are related 
to the volume of the confidence band in the fixed effects model
and to the $\mathrm{IMSE}$-criterion, respectively,
are indicated by vertical dotted lines.
\hfill
$\Box$

\subsection{Case study: diagnostics in ophthalmology}
\label{subsec:ex-perimetry}
\begin{figure}
	\centering
	\includegraphics[width=0.45\textwidth]{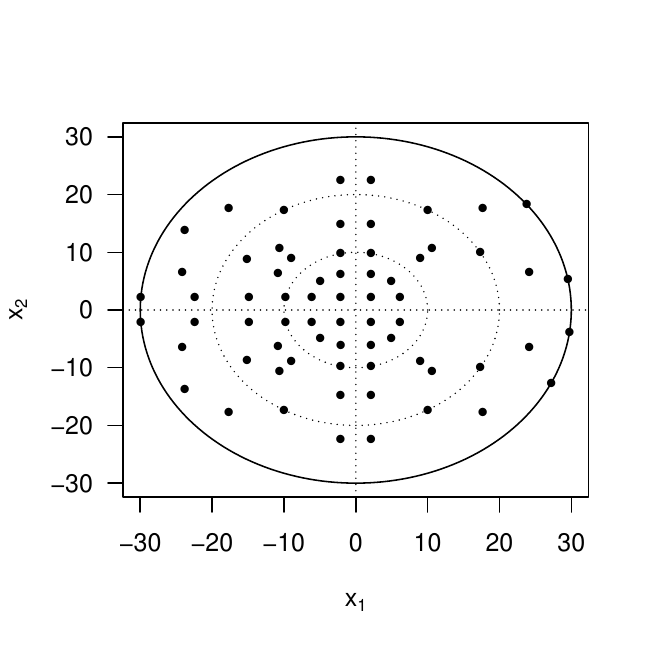}
	\hspace{5mm}
	\includegraphics[width=0.45\textwidth]{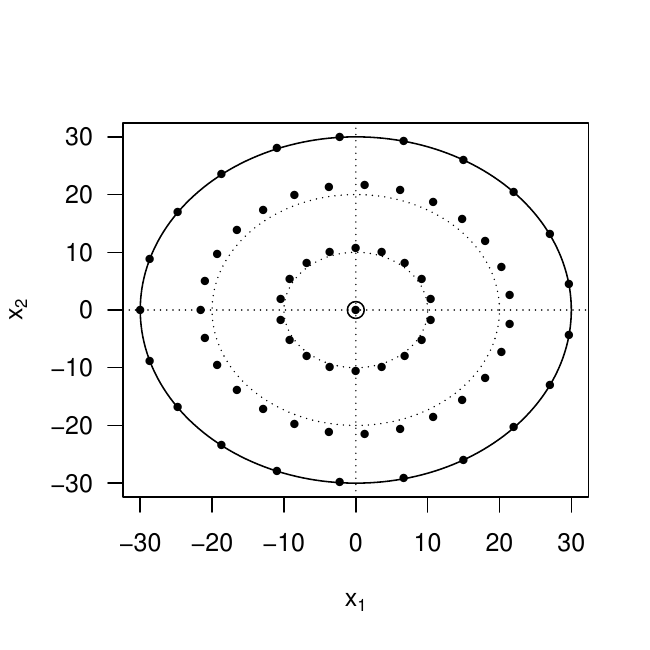}
	\caption{Perimetry, initial grid (left), optimized grid (right)}
	\label{fig:perimetry-grid}
\end{figure}

\mbox{}
\\
In this example we refer to an
experiment for calibrating a perimeter, 
i.e.,
a device for an eye examination 
which serves to detect
dysfunction in the visual field
\cite[see][]{schw2}.
In particular, we deal with static perimetry
where the response is
differential luminance sensitivity [in dBs]
measured on a grid of $m$ measurement points
located in the visual field. 
As data source,
we access an
age related study 
conducted at the University Eye Hospital in T\"ubingen
\cite[cf.,][]{schw2}.
In the whole study, 
$83$ healthy test persons were included
with age ranging from ten to eighty years 
and intentionally twelve subjects per each age decade.
Per each test person,
one eye has been examined,
and the location of the measurements
has been
standardized according to anatomic symmetry: 
Measurement locations at left eyes have been matched to right ones 
by reflection at the vertical axis 
such that lateral and nasal orientation were preserved.
For each subject, a total number of $m = 68$ measurements 
were taken at $68$ standardized settings $\x_{j}$ 
in the plane representing the visual field.
These $68$ measurement settings
were located at identical positions for all subjects
and are shown in Figure~\ref{fig:perimetry-grid} (left panel).

The full data set contains
some missing values,
and the analysis of the data shows a significant aging effect
\cite[see][]{schw2}.
In order to ensure a homogeneous response structure
as demanded in the model equation~\ref{eq:model-individual}, 
we restrict the calibration experiment 
in the present example to
the subset of $n = 12$ test persons 
with age ranging in the decade from thirty to forty years.
Within this age decade, responses may be considered
to be homogeneous.
Further, in this subset, the data are completely recorded
and do not contain any missing values.
Thus, estimation of the population parameters $\B$
can be done as described in Section~\ref{sec:model}
(cf., Section~\ref{sec:aux-example-hillofvision} in the Appendix).

To represent the anatomy of the eye
and the region of interest of the visual field,
a circular design region 
$\XX = \{\x = (x_{1}, x_{2}) \in \mathbb{R}^{2}; \,
	´\|\x\| = \sqrt{x_{1}^{2} + x_{2}^{2}} \leq r_{\max}\}$ 
is supposed for the measurement locations
with maximal \textit{excentricity\/} $r_{\max} = 30$ 
measured in angular degree
which arises from the spherical structure of the eye.
The design region $\XX$ covers all locations $\x_{j}$
of the original grid pictured 
in the left panel of Figure~\ref{fig:perimetry-grid}.

To reflect specifics of the visual ability
proposed by the examining ophthalmologists,
we reparameterize the design region in terms of polar coordinates
$(r, \theta)$, 
where $r = \|\x\|$ is the excentricity
and $\theta = \atan(x_{2} / x_{1})$ is the angular position 
of the location $\x = (x_{1}, x_{2})^{\top}$ 
relative to the positive (standardized temporal) horizontal axis
in counterclockwise orientation.
We, thus, consider the resulting rectangular design region 
$\XX_{\mathrm{polar}} =  \XX_{R} \times \XX_{\Theta}$,
where $\XX_{R} = [0, r_{\max}]$ 
and $\XX_{\Theta} = [0, 360)$ 
are the marginal design regions
for the excentricity $r$
and the angular position $\theta$,
respectively.

For the full data set of $83$ subjects
with age ranging from ten to eighty years,
a model was fitted 
in \cite{schw2}
by a stepwise variable selection
under the constraint that cosine and sine terms have to occur in pairs.
This model contained sixteen parameters
of which six were related to the influence of aging.

As test persons are assumed to be homogeneous within a decade,
age dependence can be neglected,
and the variables in \cite{schw2} can be reduced to
the vector
\begin{equation}
	\label{eq:ex-peri-regression-function}
	\f(r, \theta) 
	= (1, r, r^{2}, r^3, 
	r \cos(\theta), r \sin(\theta), r^{2} \cos(\theta), r^{2} \sin(\theta), 
	r \cos(2 \theta), r \sin(2 \theta))^{\top} 
\end{equation}
of $p = 10$ regression functions.
Incorporating the individual parameters
$\B_{i} = (\beta_{i0}, \ldots, \beta_{i9})^{\top}
	\sim \Nd_{10}(\B, \mathbf{\Sigma})$,
we obtain the model equation
\begin{eqnarray}
	\label{eq:ex-perimetry-model}
	Y_{ij} 
	& = &
	\beta_{i0} 
		+ \beta_{i1} r_{j} + \beta_{i2} r_{j}^{2} + \beta_{i3} r_{j}^3 
	\nonumber
	\\
	& & \qquad \mbox{}
		+ \beta_{i4} r_{j} \cos(\theta_{j}) + \beta_{i5} r_{j} \sin(\theta_{j}) 
		+ \beta_{i6} r_{j}^{2} \cos(\theta_{j}) 
		+ \beta_{i7} r_{j}^{2} \sin(\theta_{j}) 
	\nonumber
	\\
	& & \qquad \mbox{}
		+ \beta_{i8} r_{j} \cos(2 \theta_{j}) 
		+ \beta_{i9} r_{j} \sin(2 \theta_{j}) 
		+ \varepsilon_{ij} 
\end{eqnarray}
for the responses in the subset of test persons
aged between thirty and forty.

The corresponding population parameters
$\B = (\beta_{0}, \ldots, \beta_{9})^\top$
can be estimated as described in Section~\ref{sec:model}.
The resulting values are reported in
Table~\ref{tab:ex-perimetry-population-parameters}.
Note again that the covariance matrix
$\mathbf{\Sigma}$ is not involved in the
estimation of $\B$
because of complete data in the subset of subjects.
\begin{table}
	\caption{Estimated values for the fixed effects parameters
		in the perimetry example}
	\label{tab:ex-perimetry-population-parameters}
	\begin{tabular}{c|c|c}
		regression function & parameter & estimation
		\\
		\midrule
		\midrule
		$1$ & $\beta_{0}$ & $10.681632$
		\\
		$r$ & $\beta_{1}$ & $-0.357542$ 
		\\
	$r^{2}$ & $\beta_{2}$ & $\phantom{-}0.012339$ 
		\\
		$r^3$ & $\beta_{3}$ & $-0.000273$ 
		\\
		\midrule
		$r \cos(\theta)$ & $\beta_{4}$ & $-0.069980$ 
		\\
		$r \sin(\theta)$ & $\beta_{5}$ & $-0.024394$ 
		\\
		$r^{2} \cos(\theta)$ & $\beta_{6}$ & $\phantom{-}0.003744$ 
		\\
		$r^{2} \sin(\theta)$ & $\beta_{7}$ & $-0.000255$ 
		\\
		\midrule
		$r \cos(2 \theta)$ & $\beta_{8}$ & $\phantom{-}0.027771$ 
		\\
		$r \sin(2 \theta)$ & $\beta_{9}$ & $-0.0013800$ 
	\end{tabular}
\end{table}

\begin{figure}
	\centering
	\includegraphics[width=0.45\textwidth]{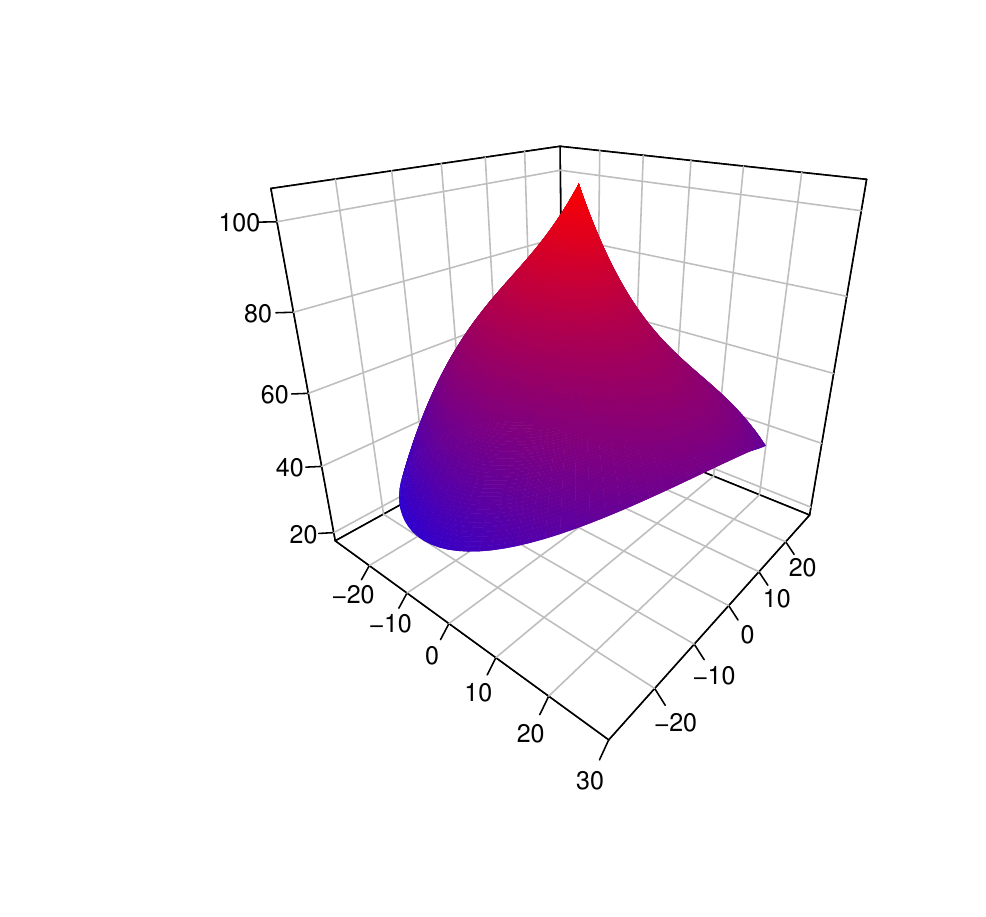}
	\hspace{5mm}
	\includegraphics[width=0.45\textwidth]{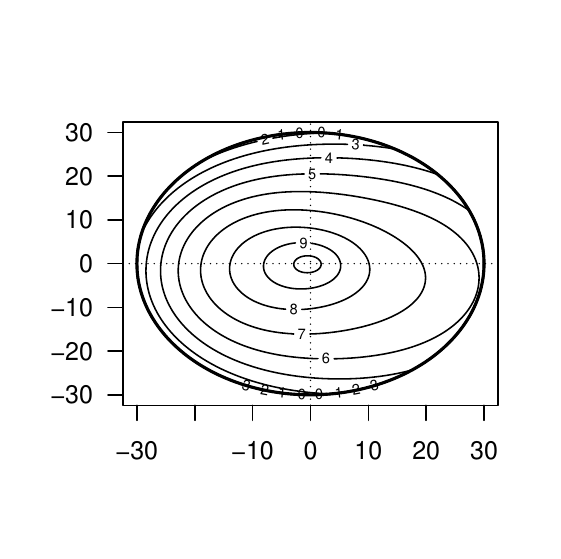}
	\caption{Hill of vision, age 30--40, mean luminescence sensitivity, 
		surface (left), contour (right)}
	\label{fig:hill-of-vision_30-40}
\end{figure}

The fitted mean response curve
$\hat{\mu}(\x) = \f(r, \theta)^{\top} \hat{\B}$
is shown in Figure~\ref{fig:hill-of-vision_30-40}
both as a surface and a contour plot.
The response surface
properly reproduces the presumed characteristics
of the visual field:
The regression functions $r$, $r^{2}$, and $r^3$
stand for the main effect of the radius
and describe
the overall decrease 
in differential luminance sensitivity 
from the center,
which is the location of highest differential luminance sensitivity,
showing an expressed peak at the center,
a plateau for intermediate values, 
and a steeper descent to the boundary of the visual field.
The interaction
terms $r \cos(\theta)$, $r \sin(\theta)$, 
$r^{2} \cos(\theta)$, and $r^{2} \sin(\theta)$
address for skewness of the visual field varying with the radius
and the
terms $r \cos(2 \theta)$ and $r \sin(2 \theta)$
serve for ellipticity of the contours,
while angular main effects $\cos(\theta)$, $\sin(\theta)$, etc., 
are excluded from the model
for reasons of continuity at the center of the visual field.

Concerning optimal design for this model,
first attempts have been made
in \cite{schw3},
where the minimax criterion
$\Phi_{G}(\xi) 
	= \max_{\x \in \XX} \f(\x)^{\top} \M(\xi)^{-} \f(\x)$
of $G$-optimality has been considered,
which corresponds to the
$\Phi_{0, \infty, \nu}$-criterion
in the present setting
when $\supp(\nu) = \XX$.

As in \cite{schw2},
we will make use of invariance
with respect of rotations.
First, we note that the
regression function $\f$
is linearly equivariant with respect to any rotation 
$\g_{\vartheta}(r, \theta) = (r, \theta + \vartheta)$ 
by an angle $\vartheta$ since
$\f(\g_{\vartheta}(r, \theta)) = \Q_{\vartheta} \f(r, \theta)$
with transformation matrix
\[
	 \Q_{\vartheta} = 
	 	\begin{pmatrix}
	 		\Id_{4} & \mathbf{0} & \mathbf{0}
	 		\\ 
	 		\mathbf{0} & \Id_{2} \otimes  \Q_{\vartheta, 1} & \mathbf{0}
	 		\\
	 		\mathbf{0} & \mathbf{0} & \Q_{\vartheta, 2} 
	 	\end{pmatrix} \, ,
\]
where
\[
	\Q_{\vartheta, k} =
		\begin{pmatrix}
			\cos(k \vartheta) & - \sin(k \vartheta) 
			\\
			\sin(k \vartheta) & \cos(k \vartheta) 
		\end{pmatrix} \, , \ k = 1, 2.
\]

The variance-covariance matrix $\mathbf{\Sigma}$ 
of the random coefficients $\B_{i}$
is invariant with respect to any rotation $\g_{\vartheta}$,
i.e., $\Q_{\vartheta}^{\top} \mathbf{\Sigma} \, \Q_{\vartheta} = \mathbf{\Sigma}$,
if it has the form
\begin{equation}
	\label{eq:ex-peri-rc-cov-matrix}
	\mathbf{\Sigma} =
		\begin{pmatrix}
			\mathbf{\Sigma}_{0} & \mathbf{0} & \mathbf{0} 
			\\ 
			\mathbf{0} & \mathbf{\Sigma}_{1} \otimes \Id_{2} & \mathbf{0} 
			\\
			\mathbf{0} & \mathbf{0} & \sigma_{2}^{2} \otimes \Id_{2}
		\end{pmatrix} \, ,
\end{equation}
where $\mathbf{\Sigma}_{0}$ 
and $\mathbf{\Sigma}_{1}$ 
are $4 \times 4$ and
$2 \times 2$ 
nonnegative-definite matrices, 
respectively,
and $\sigma_{2}^{2} \geq 0$.
This is, e.g., the case for pure random intercepts,
where $\mathbf{\Sigma} = \e_{1} \e_{1}^{\top}$
and $\e_{1}$ is the first $p$-dimensional unit vector.
As a consequence, the supplementary term $a$ is invariant
with respect to rotations
when it is of the form
$a(r, \theta) = a_{1} \f(r, \theta)^{\top} \mathbf{\Sigma} \f(r, \theta) + a_{0}$
with $\mathbf{\Sigma}$ satisfying \eqref{eq:ex-peri-rc-cov-matrix}.

Further, the weighting measure $\nu$ 
is invariant with respect to rotations $\g_{\vartheta}$,
if $\nu = \nu_{R} \otimes \bar{\nu}_{\Theta}$
factorizes into a marginal weight
$\nu_{R}$ on the marginal region $\XX_{R} = [0, r_{\max}]$ 
for the radius $r$
and a uniform weight $\bar{\nu}_{\Theta}$ 
on the marginal region $\XX_{\Theta} = [0,360)$
for the angle $\theta$.
For example, this is the case
when the weighting measure on the original, 
Cartesian design region
$\XX = \{\x;\, ||\x|| \leq r_{\max}\}$
is uniform. 
Then the marginal weight $\nu_{R}$ on the radius 
has density $\varphi_{R}(r) = 2 \, r / r_{\max}^{2}$.
When all these conditions are satisfied, 
the $\Phi_{a, q, \nu}$-criteria are invariant
with respect to rotations $\g_{\vartheta}$.

Thus, $\Phi_{a, q, \nu}$-optimal designs may be sought 
in the class of invariant designs 
$\bar{\xi} = \xi_{R} \otimes \bar{\xi}_{\Theta}$,
where $\xi_{R}$ is a marginal design
on the marginal design region $\XX_{R}$ 
for the radius $r$
and $\bar{\xi}_{\Theta} = \bar{\nu}_{\Theta}$
is uniform on the angle
\cite[see, e.g.,][or \citet{gle} for more details]{gaf2}.
Then, design optimization reduces
to finding the optimal marginal design $\xi_{R}^{*}$
which optimizes $\Phi_{a, q, \nu}(\xi_{R}^{*} \otimes \bar{\xi}_{\Theta})$.

For the corresponding moment matrix
$\M(\xi_{R} \otimes \bar{\xi}_{\Theta})$
to be nonsingular,
the marginal design $\xi_{R}$
has, at least, four mutually distinct support points. 
On the other hand,
the  sensitivity function
is constant in the angle $\theta$
and is a polynomial of degree six in the radius $r$ 
with positive leading term.
Thus, the optimal marginal design $\xi_{R}^{*}$
is supported on exactly four radii $r_{1}, \ldots, r_{4}$
with two of them located at the boundary
of the marginal design region,
$r_{1} = 0$ and $r_{4} = r_{\max}$.

Note that in the present model
with sine and cosine terms up to order two
the marginal uniform continuous design
$\bar{\xi}_{\Theta}$ may be replaced on each orbit 
(conditionally on $r$)
by a uniform discrete design with, at least, five equidistant support points
without altering the moment matrix,
while for $r = 0$ all corresponding mass
is concentrated at the center.
Hence, optimal discrete designs can be obtained, 
which will be used to generate an optimized grid.

With variance parameters
$\sigma_{\varepsilon}^{2} = 1.309$,
\begin{equation}
	\label{eq:ex-peri-dispersion}
	\mathbf{\Sigma}_{0}
	= \begin{pmatrix}
		2.538 & -3.703\,e\mbox{-}01 & 2.072\,e\mbox{-}02 & -3.700\,e\mbox{-}04
		\\
		-3.703\,e\mbox{-}01 & 6.339\,e\mbox{-}02 & -3.397\,e\mbox{-}03 
		& 5.752\,e\mbox{-}05
		\\
		2.072\,e\mbox{-}02 & -3.397\,e\mbox{-}03 & 1.881\,e\mbox{-}04 
		& -3.247\,e\mbox{-}06
		\\
		-3.700\,e\mbox{-}04 & 5.752\,e\mbox{-}05 &-3.247\,e\mbox{-}06 
		& 5.709\,e\mbox{-}08
	\end{pmatrix}, 
	\
	\begin{array}{l}
		\mathbf{\Sigma}_{1}
		= \begin{pmatrix}
			1.675\,e\mbox{-}03 & -6.390\,e\mbox{-}05
			\\
			-6.390\,e\mbox{-}05 & 3.031\,e\mbox{-}06
		\end{pmatrix},
		\\[7mm]
		\mbox{and} \quad \sigma_{22}^{2} = 2.525\,e\mbox{-}04 
	\end{array}
\end{equation}
estimated from the initial experiment 
(see Appendix~\ref{sec:aux-example-hillofvision}),
uniform weight $\nu$ on $\XX$,
$n = 12$, and $m = 68$,
the optimal marginal design $\xi_{R}^{*}$
is 
\begin{equation}
	\label{eq:ex-peri-opt-marg-design}
	\xi_{R}^{*}
	= \begin{pmatrix}
		0 & 10.61 & 21.57 & 30
		\\
		0.0375 & 0.2656 & 0.3933 & 0.3036
	\end{pmatrix} 
\end{equation}
to minimize the volume of the reference band.
By rounding the optimal frequencies $m w_{j}^{*}$ to integers,
we obtain $m_{j} = 2$, $18$, $27$, and $21$
as the number of settings on the orbits with excentricity
$r_{j}^{*} = 0$, $10.61$, $21.57$, and $30$, respectively.
This means that two observations are to be taken at the center 
($r_{1}^{*} = 0$)
and, for the other optimal values of the excentricity,
the corresponding number of settings 
may be equally spread on the related circles.
For illustration, a resulting grid is displayed in the right panel 
of Figure~\ref{fig:perimetry-grid}.

\section{Discussion}
\label{sec:discussion}
The main purpose of the present paper is
to characterize and construct designs
which minimize the volume of reference and confidence bands
in random coefficients models.
For this goal, we embed the optimization problem
into a wider class of $\Phi_{a, q, \nu}$-criteria,
which are based on the variance
of the estimated mean response curve $\hat{\mu}$
and which allow for a more general treatment.
As the mean response curve $\mu$ is not affected 
by reparameterizations of the model,
this also applies to the $\Phi_{a, q, \nu}$-criteria.
Thus, the $\Phi_{a, q, \nu}$-criteria 
may be set up even if the model is over-parameterized,
but the mean response $\mu(\x) = \f(\x)^{\top} \B$ is estimable 
for all $\x$ in the support of $\nu$.
Thus, also experiments may be handled
which include factorial explanatory variables
for which the components of $\f$ are linearly dependent,
like in analysis of variance models.

Throughout the paper,
we have assumed that the same individual design
is used for all subjects.
This is reasonable in the situation
of a calibration experiment in a homogeneous
group of test persons considered in the motivating perimetry example
of Subsection~\ref{subsec:ex-perimetry}.
However, this condition may be relaxed.
In particular, in the fixed effects model,
where there are no random coefficients,
the allocation of different observational conditions to the subjects 
does not play a role for the quality of the estimates.
Thus, individual designs are not required to be equal.

Typically, 
the support of the weighting measure $\nu$ 
indicating the region of interest
will coincide 
with the design region $\XX$.
But this does not necessarily have to be the case.
Only estimability of the mean response curve
on the support of $\nu$ 
has to be imposed.

If $\nu$ is a one-point measure at $\x$,
any $\Phi_{a, q, \nu}$-criterion is equivalent to the 
common $c$-criterion
with $\mathbf{c} = \f(\x)$
which aims at minimizing the variance 
for estimating the mean response $\mu(\x) = \f(\x)^{\top} \B$ at $\x$.

Note that, in general, the design 
which is optimal for generating a reference band
depends on both the sample size $n$ of test persons
and the number $m$ of measurements per individual.
Thus, comparison of optimal designs for varying numbers of persons or measurements
may become cumbersome.

For the perimetry example
of Subsection~\ref{subsec:ex-perimetry},
alternatively also other marginal densities $\varphi_{R}$ 
of the rotationally invariant weighting measure $\nu$ may be used,
e.g., $\varphi_{R}=1$, when stronger interest is in the center
of the visual field than in the periphery.
This will leave the qualitative structure 
of the optimal design $\xi^{*} = \xi_{R}^{*} \otimes \bar{\xi}_{\Theta}$ unchanged,
but will only affect the positions $r_{2}^{*}$ and  $r_{3}^{*}$
of the interior marginal orbits and the values of the optimal weights
$w_{j}^{*}$.

In the perimetry example
of Subsection~\ref{subsec:ex-perimetry},
we have tacitly made two simplifications.
First, we assumed a circular design region.
From the initial grid in Figure~\ref{fig:perimetry-grid},
an elliptical design region could seem to be more appropriate
with a reduced maximal vertical excentricity of about $23$ instead of $30$.
The circular structure could then be achieved 
by a scale transformation of the second component $x_{2}$.
However, to allow for use of rotational invariance,
we would have to refit the model for the mean response surface.
Then, the optimal design would have the same structure
as derived in the example.
In order to stay closer to the original example in \cite{schw2},
we decided to keep the circular design region
with all over excentricity $30$.

Second, we did not take the \textit{blind spot\/} into account,
which is located at a temporal excentricity of about $x_{1} = 15$
in the visual field.
The initial grid (Figure~\ref{fig:perimetry-grid}, left panel),
reflects the blind spot by missing observational settings close-by. 
The mean response surface is then fitted outside an area around the blind spot.
For making use of the concept of rotational invariance,
we decided to ignore the blind spot.
The obtained optimal design can then be used as a benchmark to compare with
and as a starting point for more specific solutions.

\section*{Acknowledgment} This work has been partially funded by the DFG-project PR-1615/3-1 (project number 533007746) and by the Slovak Research and Development Agency (VEGA project no. 1/0480/26).
The example from ophthalmology in Subsection~\ref{subsec:ex-perimetry}
originates from a research project when the last author (R.\ S.) 
was with the Institute of Medical Biometry at the University of T\"ubingen.
He is grateful to Ulrich Schiefer 
(University Eye Hospital, T\"ubingen, and University of Applied Sciences, Aalen)
for providing the data on perimetric measurements used in this example.
Also thanks to Matthias Moll for providing estimates based on the initial data 
\citep{moll}.
Finally, we would like to thank Norbert Gaffke for helpful discussion and alternative computation which supported our findings.

\appendix
\section{Proofs}
\label{sec:proofs}

\begin{proof}[Proof of Lemma~\ref{lem:convex}.]
	We will show that
	$\tilde{\Phi}_{a, q, \nu}(\xi) = \Phi_{a, q, \nu}(\xi)^{-1/q}$
	is concave in $\xi$.
	From this, it follows that
	$\Phi_{a, q, \nu}(\xi) = \tilde{\Phi}_{a, q, \nu}(\xi)^{-q}$
	is convex.
	
	Let $c_{\x}(\xi) = \left(\f(\x)^{\top} \M(\xi)^{-1} \f(\x)\right)^{-1}$.
	Then, for every $\x$, $c_{\x}$ is an information functional \cite[see][p.~63]{puk} and,
	hence, $c_{\x}$ is concave in $\xi$.
	
	Further, let $h_{a}(c) = \left(c^{-1} + a\right)^{-1}$ for $c > 0$.
	Then, for every $a \geq 0$, $h_{a}$ is 
	concave and increasing in $c$.
	
	Thus, for all $a$ and all $\x$, 
	$h_{a}(c_{\x}(\xi)) = \left(\f(\x)^{\top} \M(\xi)^{-1} \f(\x) + a\right)^{-1}$
	is concave in $\xi$.
	Hence, in particular,
	$\left(\f(\x)^{\top} \M(\xi)^{-1} \f(\x) + a(\x)\right)^{-1}$
	is concave in $\xi$ for all $\x$.
	
	Now, let 
	$\|\gamma\|_{-q} 
		= \left(\int |\gamma(\x)|^{-q} \nu(\diff \x)\right)^{-1/q}$
	be the $(-q)$th mean of a function $\gamma$ 
	with respect to the measure $\nu$,
	i.e., $\tilde{\Phi}_{q, a, \nu}(\xi) 
		= \|\left(\f^{\top} \M(\xi)^{-1} \f + a\right)^{-1}\|_{-q}$.
	Then we obtain
	\begin{eqnarray*}
		\label{eq:concavity-minkowski}
		\tilde{\Phi}_{q, a, \nu}(\alpha \xi_{1} + (1-\alpha) \xi_{2}) 
		& \geq & 
		\|\alpha \left(\f^{\top} \M(\xi_{1})^{-1} \f + a\right)^{-1} 
			+ (1-\alpha) \left(\f^{\top} \M(\xi_{2})^{-1} \f + a\right)^{-1}\|_{-q}
		\\
		& \geq &
		\|\alpha \left(\f^{\top} \M(\xi_{1})^{-1} \f + a\right)^{-1}\|_{-q} 
			+ \|(1-\alpha) 
					\left(\f^{\top} \M(\xi_{2})^{-1} \f + a\right)^{-1}\|_{-q}
		\\
		& = &
		\alpha \tilde{\Phi}_{q, a, \nu}(\xi_{1}) 
			+ (1-\alpha) \tilde{\Phi}_{q, a, \nu}(\xi_{2}) \, ,
	\end{eqnarray*}
	where the first inequality follows from the pointwise concavity
	of $\left(\f(\x)^{\top} \M(\xi)^{-1} \f(\x) + a(\x)\right)^{-1}$,
	the second inequality by the reverse Minkowski inequality
	$\|\gamma_{1} + \gamma_{2}\|_{-q} 
		\geq \|\gamma_{1}\|_{-q} + \|\gamma_{2}\|_{-q}$,
	and the last equality by the homogeneity of $\|\cdot\|_{-q}$,
	which proves the concavity of $\tilde{\Phi}_{q, a, \nu}$.
\end{proof}

\begin{proof}[Proof of Theorem~\ref{thm:toc}.]
	We will show that the directional derivative
	\[
		F_{\Phi_{a, q, \nu}}(\xi, \eta)
			= \lim_{\alpha \downarrow 0} \frac{1}{\alpha}
				\left(
					\Phi_{a, q, \nu}\left((1-\alpha) \, \xi + \alpha \, \eta\right)
						- \Phi_{a, q, \nu}(\xi)\right)
	\]	
	of $\Phi_{a, q, \nu}$ at $\xi$ in the direction of $\eta$
	is given by
	\begin{equation}
		\label{eq:dir-dev}
		F_{\Phi_{a, q, \nu}}(\xi, \eta)
		= - q \int \left(\f(\x)^{\top} \M(\xi)^{-1} \f(\x) + a(\x)\right)^{q-1}	
				\f(\x)^{\top} \M(\xi)^{-1} \left(\M(\eta) - \M(\xi)\right) 
					\M(\xi)^{-1} \f(\x) \,
				\nu(\diff \x) \, .		
	\end{equation}
	
	Then, $\Phi_{a, q, \nu}$ is convex by Lemma~\ref{lem:convex}
	and differentiable, 
	i.e., $F_{\Phi_{a, q, \nu}}(\xi, \eta)$ is linear in $\eta$.
	By the general equivalence theorem of \cite{whi},
	the design $\xi^{*}$ is $\Phi_{a, q, \nu}$-optimal 
	if and only if $F_{\Phi_{a, q, \nu}}(\xi, \delta_{\x}) \geq 0$
	for all $\x \in \XX$,
	where $\delta_{\x}$ is the one-point (Dirac) measure at $\x$.
	Because $\M(\delta_{\x}) = \f(\x) \f(\x)^{\top}$,
	this condition is seen to be equivalent 
	to the optimality condition~\eqref{eq:oc}
	after rearranging terms.
	Further, equality holds for all support points of $\xi^{*}$	
	\cite[cf.][Chapter~3]{sil}.
	
	To establish equation~\eqref{eq:dir-dev} for given $\eta$,
	let 
	\[
		\phi_{\x}(\alpha) 
		= \left(\f(\x)^{\top} \M((1-\alpha) \, \xi + \alpha \, \eta)^{-1} \f(\x) 
				+ a(\x)\right)^{q} .
	\]
	The derivative of $\phi_{\x}(\alpha)$ with respect to $\alpha$ is
	\begin{eqnarray}
		\label{eq:phi-x-prime}
		\phi_{\x}^{\prime}(\alpha)	
		& = &
		- q \left(\f(\x)^{\top} 
						\M((1-\alpha) \, \xi + \alpha \, \eta)^{-1} \f(\x) 
						+ a(\x)\right)^{q-1}
		\nonumber
		\\
		& & \qquad	
		\f(\x)^{\top} \M\left((1-\alpha) \, \xi + \alpha \, \eta\right)^{-1} 
			\left(\M(\eta) - \M(\xi)\right) 
			\M\left((1-\alpha) \, \xi + \alpha \, \eta\right)^{-1} \f(\x) \, .
	\end{eqnarray}
	Since $\f$ and $a$ are continuous in $\x$, 
	$\phi_{\x}^{\prime}(\alpha)$	
	is a continuous function of $(\x, \alpha)$ on 
	the compact set $\XX \times [0,\alpha_{0}]$ 
	for some $0 < \alpha_{0} < 1$. 
	Hence, $|\phi_{\x}^{\prime}(\alpha)|$
	is uniformly bounded for all $(\x, \alpha) \in \XX \times [0,\alpha_{0}]$.
	
	Further, by the mean value theorem,
	$\frac{1}{\alpha}
			\left(\phi_{\x}(\alpha) - \phi_{\x}(0)\right)
		= \phi_{\x}^{\prime}(\alpha^{\prime})$
	for some $0 < \alpha^{\prime} < \alpha$
	and is, hence, also
	uniformly bounded for all $(\x, \alpha) \in \XX \times [0,\alpha_{0}]$.
	Then, by the dominated convergence theorem,
	integration and differentiation can be interchanged
	in the directional derivative,
	\begin{eqnarray*}
		\label{eq:dir-dev-exchange}
		F_{\Phi_{a, q, \nu}}(\xi, \eta)
		& = &
		\lim_{\alpha \downarrow 0} \frac{1}{\alpha}
			\int \left(\phi_{\x}(\alpha) - \phi_{\x}(0)\right) \, \nu(\diff \x)
		\\
		& = &
		\int \lim_{\alpha \downarrow 0} \frac{1}{\alpha}
			\left(\phi_{\x}(\alpha) - \phi_{\x}(0)\right) \, \nu(\diff \x)
		\\
		& = &
		\int \phi_{\x}^{\prime}(0) \, \nu(\diff \x) \, ,
	\end{eqnarray*}
	which, together with \eqref{eq:phi-x-prime}, proves \eqref{eq:dir-dev}.
\end{proof}
\raggedbottom

\section{Auxiliary results for Example~\ref{subsec:ex-perimetry}}
\label{sec:aux-example-hillofvision}
For optimization of the product type design 
$\xi_{R} \otimes \bar{\xi}_{\Theta}$,
we consider the
resulting optimization problem
for the marginal design $\xi_{R}$ on the 
marginal design region $\XX_{R} = [0, r_{\max}]$ of the radius $r$.
Define by $\f_{R}(r) = (1, r, r^{2}, r^{3})^{\top}$ 
the marginal regression function
and by $\M_{R}(\xi_{R}) = \int \f_{R} \f_{R}^{\top} \diff \xi_{R}$
the corresponding marginal moment matrix of $\xi_{R}$.

Let $\e_{k}$ be the $k$th unit vector of dimension $p_{R} = 4$ 
and $\mathbf{A} = (\e_{2}, \e_{3})$ the $p_{R} \times 2$ incidence matrix
for components $2$ and $3$.
Then, for the full model, 
the moment matrix of the  product type designs $\xi_{R} \otimes \bar{\xi}_{\Theta}$
has the form 
\begin{equation}
	\label{eq:ex-peri-fe-info-matrix}
	\M(\xi_{R} \otimes \bar{\xi}_{\Theta}) =
	\begin{pmatrix}
		\M_{R}(\xi_{R}) & \mathbf{0} & \mathbf{0} 
		\\ 
		\mathbf{0} 
			& \frac{1}{2} 
				\left(\mathbf{A}^{\top} \M_{R}(\xi_{R}) \, 
					\mathbf{A}\right) 
				\otimes \Id_{2} 
			& \mathbf{0} 
		\\
		\mathbf{0} & \mathbf{0} 
		& \frac{1}{2} 
			\left(\e_{2}^{\top} \M_{R}(\xi_{R}) \, \e_{2}\right) \, \Id_{2}
	\end{pmatrix} \, .
\end{equation}
\begin{figure}
	\centering
	\includegraphics[width=0.45\textwidth]{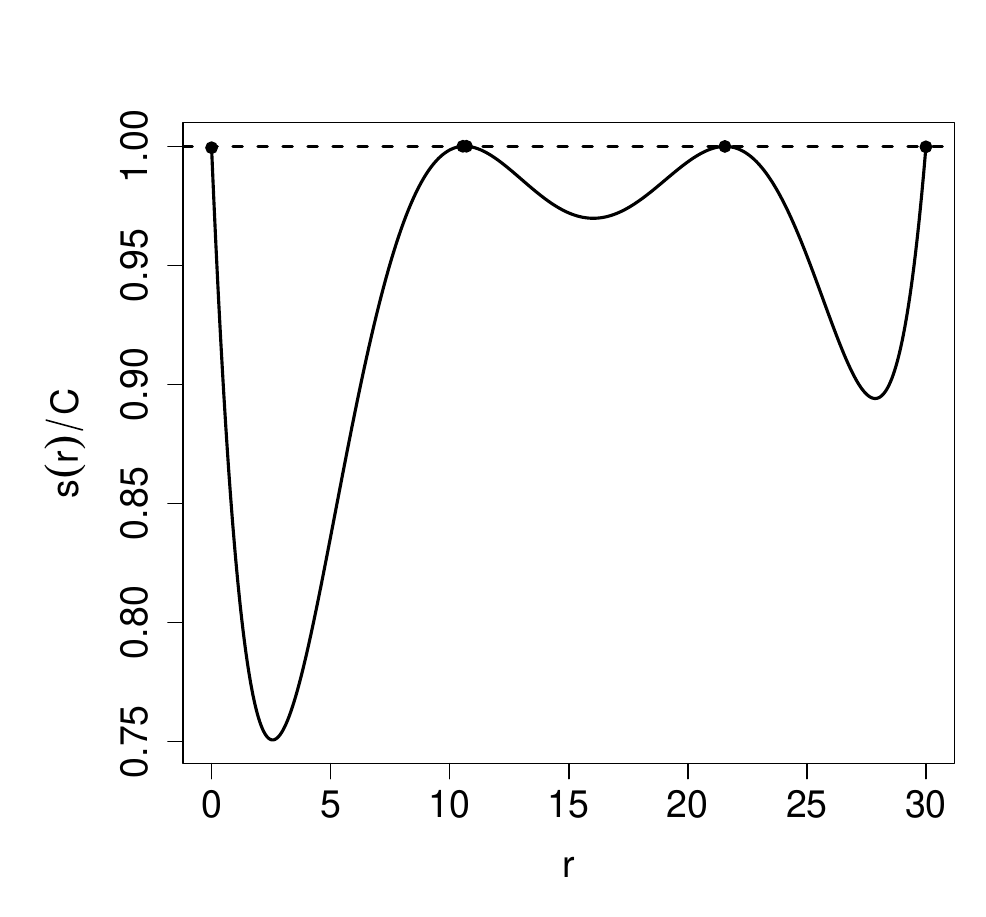}
	\caption{Scaled sensitivity function 
		$\psi_{R}(r, \xi_{R}^{*}) / \Psi_{R}(\xi_{R}^{*})$}
	\label{fig:hill-of-vision_sensitivity}
\end{figure}

The fixed effects variance function 
$\f(r, \theta)^{\top} \M(\xi_{R} \otimes \bar{\xi}_{\Theta})^{-1} \f(r, \theta)$
is constant in the angle $\theta$
and can be written as
\[
	v_{R}(r, \xi_{R}) 
	= \f_{R}(r)^{\top} 
			\left(
				\M_{R}(\xi_{R})^{-1} 
					+ \, 2 \, \mathbf{A} 
						\left(\mathbf{A}^{\top} \M_{R}(\xi_{R}) \, 
							\mathbf{A}\right)^{-1} 
						\mathbf{A}^{\top}
					+ \frac{2}{\e_{2}^{\top} \M_{R}(\xi_{R}) \, \e_{2}} \,
						\e_{2} \, \e_{2}^{\top} 
			\right)
			\f_{R}(r) \, ,
\]
say.
Similarly, 
when the random effects variance has the form~\eqref{eq:ex-peri-rc-cov-matrix},
the variance function
$\f(r, \theta)^{\top} \mathbf{\Sigma} \, \f(r, \theta) 
	= \f_{R}(r)^{\top} \mathbf{\Sigma}_{R} \, \f_{R}(r)$
is also constant in $\theta$,
where
\[
	\mathbf{\Sigma}_{R}
		= \mathbf{\Sigma}_{0} 
		+ \mathbf{A} \, \mathbf{\Sigma}_{1} \, \mathbf{A}^{\top}
		+ \sigma_{2}^{2} \, \e_{2} \, \e_{2}^{\top} .	
\]
Further, the uniform weighting measure on the Cartesian coordinates
$(x_{1}, x_{2})$ of the circular design region $\XX$
induces a marginal weighting measure on the radius $r$ 
with density $\varphi_{R}(r) = \frac{2}{r_{\max}^{2}} r$ on $[0, r_{\max}]$.
Hence,
the marginal criterion to be optimized becomes
\begin{equation}
	\label{eq:ex-perimetry-criterion-function}
	\Phi_{R}(\xi_{R}) 
	= \frac{2}{r_{\max}^{2}}
		\int_{0}^{r_{\max}} 
			\left(v_{R}(r, \xi_{R}) + a_{R}(r)\right)^{1/2}
			r \diff r \, ,
\end{equation}
where 
$a_{R}(r) = a_{1} \f_{R}(r)^{\top} \D_{R} \, \f_{R}(r) + a_{0}$
is the marginal supplementary term
and $\D_{R} = \mathbf{\Sigma}_{R} / \sigma_{\varepsilon}^{2}$
is the marginal covariance ratio.
The convexity of $\Phi_{R}$ inherits from the original problem on the circle.
Up to a multiplicative constant,
the sensitivity function of 
the marginal criterion $\Phi_{R}$ is
\begin{eqnarray*}
	\psi_{R}(r, \xi_{R})
	& = &
	\f_{R}(r)^{\top}
	\Bigg[
	\int_{0}^{r_{\max}} \frac{1}%
	{\left(v(s, \xi_{R}) + a_{R}(s)\right)^{1/2}}
	\\
	&&
	\hspace*{20mm}
	\Bigg(
	\M_{R}(\xi_{R})^{-1} 
	\f_{R}(s) \,
	\f_{R}(s)^{\top} 
	\M_{R}(\xi_{R})^{-1}
	\\
	&&
	\hspace*{20mm}
	\mbox{} + 2 \, \mathbf{A} 
	\left( \mathbf{A}^{\top} \M_{R}(\xi_{R}) \, \mathbf{A} \right)^{-1} 
	\mathbf{A}^{\top} 
	\f_{R}(s) \,
	\f_{R}(s)^{\top} 
	\mathbf{A} 
	\left( \mathbf{A}^{\top} \M_{R}(\xi_{R}) \, \mathbf{A} \right)^{-1} 
	\mathbf{A}^{\top}
	\\
	&&
	\hspace*{20mm}
	\mbox{} + \frac{2 \, \left(\e_{2}^{\top} 
		\f_{R}(s)\right)^{2}}%
	{\left(\e_{2}^{\top} \M_{R}(\xi_{R}) \, \e_{2} \right)^{2}} \,
	\e_{2} \,
	\e_{2}^{\top} 
	\Bigg) \,
	s \, \diff s
	\Bigg] \  
	\mathbf{f}_{R}(r) \, .
\end{eqnarray*}	

\begin{proposition}
	\label{prop:ex-peri-marginal-oc}
	Let  
	\[
		\xi_{R}^{*}
		= \begin{pmatrix}
			r_{1}^{*} & \ldots & r_{\ell}^{*}
			\\
			w_{1}^{*} & \ldots & w_{\ell}^{*}
		\end{pmatrix}
	\] 
	be a design on $[0, r_{\max}]$
	with nonsingular moment matrix $\M_{R}(\xi_{R}^{*})$.
	Then $\xi_{R}^{*}$ is $\Phi_{R}$-optimal 
	if and only if
	\begin{equation*}
		\psi_{R}(r, \xi_{R}^{*}) 
		\leq
		\Psi_{R}(\xi_{R}^{*}) 
	\end{equation*}	
	for all $r \in [0, r_{\max}]$,
	where 
	$\Psi_{R}(\xi_{R}^{*}) 
		= \sum_{j=1}^{\ell} w_{j}^{*} \, \psi_{R}(r_{j}^{*}, \xi_{R}^{*})$.
	Equality holds for all support points $r_{j}^{*}$ of $\xi_{R}^{*}$.
\end{proposition}

To obtain the marginal supplementary term $a_{R}(r)$,
we estimate the variance
$\sigma_{\varepsilon}^{2}$
of the errors $\varepsilon_{ij}$
and the covariance matrix 
$\mathbf{\Sigma}$
of the random coefficients $\B_{i}$
from the initial data set:
For each test person $i$, 
we determine the individual estimates
$\hat{\B}_{i, \mathrm{ind}} = (\F^{\top} \F)^{-1} \F^{\top} \y_{i}$
of the person parameters $\B_{i}$
based on the observations $\y_{i}$ of subject $i$ only.
Their average 
$\hat{\B} = \frac{1}{n} \sum_{i=1}^{n} \hat{\B}_{i, \mathrm{ind}}$
is the BLUE of $\B$
(see Section~\ref{sec:model}).
$\sigma_{\varepsilon}^{2}$
is estimated by the residual variance
$\hat{\sigma}_{\varepsilon}^{2}
= \frac{1}{n (m - p)} \sum_{i=1}^{n} \sum_{j=1}^{m} (y_{ij} - \f(\x_{j})^{\top} \hat{\B}_{i, \mathrm{ind}})^{2}$
and 
$\Cov(\hat{\B}_{i, \mathrm{ind}})$
by the corresponding empirical covariance matrix
$\widehat{\Cov}(\hat{\B}_{i, \mathrm{ind}}) 
	= \frac{1}{n-1} 
		\sum_{i=1}^{n} (\hat{\B}_{i, \mathrm{ind}} - \hat{\B}) 
						(\hat{\B}_{i, \mathrm{ind}} - \hat{\B})^{\top}$.
Because
$\Cov(\hat{\B}_{i, \mathrm{ind}}) 
	= \mathbf{\Sigma} + \sigma_{\varepsilon}^{2} (\F^{\top} \F)^{-1}$,
a preliminary estimate 
of $\mathbf{\Sigma}$ 
can be obtained by
$\hat{\mathbf{\Sigma}}_{\mathrm{pre}}
	= \widehat{\Cov}(\hat{\B}_{i, \mathrm{ind}})
		- \hat{\sigma}_{\varepsilon}^{2} (\F^{\top} \F)^{-1}$.
However, this preliminary estimate  
is not necessarily nonnegative-definite,
nor will it meet the block diagonal structure~\eqref{eq:ex-peri-rc-cov-matrix}.
Thus $\hat{\mathbf{\Sigma}}_{\mathrm{pre}}$ needs to be adjusted 
such that the resulting estimate matches 
these requirements:
First, we replace all entries in $\hat{\mathbf{\Sigma}}_{\mathrm{pre}}$
by $0$ which are structural zeroes in~\eqref{eq:ex-peri-rc-cov-matrix}.
Second, we average those entries which have to be identical
in~\eqref{eq:ex-peri-rc-cov-matrix}.
Third, if the resulting matrix is not nonnegative-definite,
a small multiple of the inverse moment matrix $(\F^{\top} \F)^{-1}$ is added
to achieve nonnegative-definiteness.
As outcome of this procedure,
the relevant blocks
in the covariance matrix $\mathbf{\Sigma}$
are displayed in equation~\eqref{eq:ex-peri-dispersion}.
The resulting
marginal covariance ratio is
\begin{equation*}
	\label{eq:ex-peri-cov-ratio}	
	\D_{R}
	=
	\begin{pmatrix}
		1.939 & -2.829\,e\mbox{-}01 & 1.583\,e\mbox{-}02 & -2.829\,e\mbox{-}04
		\\
		-2.829\,e\mbox{-}01 & 4.990\,e\mbox{-}02 & -2.643\,e\mbox{-}03 
		& 4.393\,e\mbox{-}05
		\\
		1.583\,e\mbox{-}02 & -2.643\,e\mbox{-}03 & 1.460\,e\mbox{-}04 
		& -2.480\,e\mbox{-}06
		\\
		-2.829\,e\mbox{-}04 & 4.393\,e\mbox{-}05 & -2.480\,e\mbox{-}06 
		& 4.361\,e\mbox{-}08
	\end{pmatrix} \, .
\end{equation*}

The optimality of the numerically obtained
marginal design $\xi_{R}^{*}$
reported in equation~\eqref{eq:ex-peri-opt-marg-design}
is supported visually
by the behavior of the sensitivity function of 
the marginal criterion $\Phi_{R}$ 
shown in Figure~\ref{fig:hill-of-vision_sensitivity}.
There, the scaled marginal sensitivity function
$\psi_{R}(r, \xi_{R}^{*}) / \Psi_{R}(\xi_{R}^{*})$
is seen to be bounded by one.
According to Proposition~\ref{prop:ex-peri-marginal-oc},
this establishes the $\Phi_{R}$-optimality of $\xi_{R}^{*}$.

\bibliographystyle{plainnat}  
\bibliography{od-refcurves}

@article{det2,
    author = {Dette, H. and O'Brien, T.E.},
    title = "{Optimality criteria for regression models based on predicted variance}",
    journal = {Biometrika},
    volume = {86},
    pages = {93-106},
    year = {1999},
}

@article{ent,
 author               = {M. Entholzner and N. Benda and T. Schmelter and R. Schwabe},
 journal              = {Biometrical Letters - Listy Biometryczne},
 pages                = {25-41},
 title                = {{A note on designs for estimating population parameters}},
 volume               = {42},
 year                 = {2005},
 }

@incollection{gaf2,
	author = {Gaffke, N. and Heiligers, B.},
	editor = {Ghosh, S. and Rao, C.R.},
	title = {{Approximate designs for polynomial regression: Invariance, admissibility, and optimality}},
	booktitle = {Handbook of Statistics 13: Design and Analysis of Experiments},
	pages = {1149-1199},
	year = {1996},
	publisher = {Elsevier, Amsterdam},
}

@article{gla,
 author               = {Gladitz, J. and Pilz, J.},
 journal              = {Mathematische Operationsforschung und Statistik, Series Statistics},
 pages                = {371-385},
 title                = {{Construction of optimal designs in random coefficient regression models}},
 volume               = {13},
 year                 = {1982},
 }

@article{gle,
	author               = {Glemser, T. and Schwabe, R.},
	journal              = {Statistics and Computing},
	pages                = {81},
	title                = {{D-optimal Subsampling Design for Multiple Linear Regression on Massive Data}},
	volume               = {36},
	year                 = {2026},
}

@article{kie59jrssb,
 author               = {J. Kiefer},
 journal              = {Journal of the Royal Statistical Society, Series B},
 pages                = {272--304},
 title                = {Optimum experimental designs},
 volume               = {21},
 year                 = {1959},
 }

@article{kie,
 author               = {J. Kiefer},
 journal              = {Annals of Statistics},
 pages                = {849-879},
 title                = {General equivalence theory for optimum designs (approximate theory)},
 volume               = {2},
 year                 = {1974},
 }

@masterthesis{moll,
	author               = {Moll, M.},
	school            = {Diplomarbeit, Otto von Guericke University, Magdeburg},
	title                = {{Bestimmung von Referenzb\"andern in Linearen 	Gemischten Modellen mit einer Anwendung in der Perimetrie. Diploma Thesis, Otto von Guericke University, Magdeburg}},
	year                 = {2013},
}

@article{pru1,
 author               = {Prus, M. and Schwabe, R.},
 journal              = {Journal of the Royal Statistical Society: Series B},
 pages                = {175-191},
 title                = {Optimal designs for the prediction of individual parameters in hierarchical models},
 volume               = {78},
 year                 = {2016},
 }

@book{puk,
 author               = {Pukelsheim, F.},
 publisher            = {Wiley, New York},
 title                = {Optimal Design of Experiments},
 year                 = {1993},
 }

@Manual{rcore,
    title = {R: A Language and Environment for Statistical Computing},
    author = {{R Core Team}},
    organization = {R Foundation for Statistical Computing},
    address = {Vienna, Austria},
    year = {2026},
    doi = {10.32614/R.manuals},
    url = {https://www.R-project.org/},
}

@book{schw,
 author               = {Schwabe, R.},
 publisher            = {Springer, New York},
 title                = {Optimum Designs for Multi-Factor Models},
 year                 = {1996},
 }

@incollection{schw2,
	author = {Schwabe, R. and Vonthein, R. and Ata, N. and Paetzold, J. and Dietrich, T.J. and Schiefer, U.},
	editor = {Wall, M. and Mills, R.P.},
	title = {Modeling the hill of vision},
	booktitle = {Perimetry Update 2000/2001},
	pages = {71-79},
	year = {2001},
	publisher = {Kugler, The Hague},
}

@incollection{schw3,
	author = {Schwabe, R.},
	editor = {Kaufmann, J. and Dahms, S.},
	title = {{Design f\"ur Referenz- und Verlaufskurven -- 
	oder: Statistisches Design in der Perimetrie: 
	Ein Beispiel aus der medizinischen Diagnostik}},
	booktitle = {Statistische Methoden in der empirischen Forschung. Kurzfassungen von Vortr\"agen der Wintersemester 2005/2006 und 2006/2007},
	pages = {213-219},
	year = {2007},
	publisher            = {Bayer Schering Pharma AG, Berlin},
}

@book{sil,
 author               = {S. D. Silvey},
 publisher            = {Chapman \& Hall, London},
 title                = {{Optimal Design}},
 year                 = {1980},
 }

@article{whi,
 author               = {Whittle, P. },
 journal              = {Journal of the Royal Statistical Society. Series B },
 pages                = {123-130},
 title                = {Some General Points in the Theory of Optimal Experimental Design},
 volume               = {35},
 year                 = {1973},
 }

\end{document}